\documentclass[11pt,letterpaper]{article}
\usepackage[margin=1in]{geometry}
\usepackage{needspace}
\usepackage[T1]{fontenc}
\usepackage{lmodern,microtype,amsmath,amsthm,amssymb,booktabs,tikz}
\usetikzlibrary{arrows.meta,positioning,calc,backgrounds,shapes.geometric}
\usepackage[colorlinks,linkcolor=blue!55!black,citecolor=blue!55!black,urlcolor=blue!55!black]{hyperref}
\usepackage{aliascnt}
\usepackage[nameinlink,noabbrev]{cleveref}
\newtheorem{theorem}{Theorem}[section]
\newaliascnt{lemma}{theorem}
\newtheorem{lemma}[lemma]{Lemma}
\aliascntresetthe{lemma}
\newaliascnt{proposition}{theorem}
\newtheorem{proposition}[proposition]{Proposition}
\aliascntresetthe{proposition}
\newcommand{\thmstatetitle}{}
\newtheorem*{thmstateenv}{\thmstatetitle}
\newcommand{\thmstate}[3][]{%
\begingroup
\renewcommand{\thmstatetitle}{\Cref{#2}}%
\begin{thmstateenv}[#1]
#3
\end{thmstateenv}
\endgroup}
\theoremstyle{definition}
\newtheorem{ruleenv}{Reduction Rule}
\newtheorem*{definition}{Definition}
\crefname{ruleenv}{rule}{rules}
\Crefname{ruleenv}{Rule}{Rules}
\newcommand{\problem}[3]{\par\medskip\noindent\fbox{\begin{minipage}{.972\linewidth}
\textsc{#1}\par\smallskip\textbf{Input.} #2\par\smallskip
\textbf{Parameter.} The nonnegative integer $k$.\par\smallskip\textbf{Question.} #3\end{minipage}}\par\medskip}
\newcommand{\step}[1]{\par\smallskip\noindent\textbf{#1}\enspace}
\newcommand{\bigO}{\mathcal{O}}
\newcommand{\C}{\mathcal C}
\newcommand{\N}{\mathcal N}
\newcommand{\del}{\setminus}
\newcommand{\Cut}{\operatorname{CutCover}}
\newcommand{\reach}{\operatorname{Reach}}
\newcommand{\arx}[1]{\href{https://arxiv.org/abs/#1}{arXiv:#1}}

\newcommand{\edgesfvs}{\textnormal{\textsc{ESFVS}}}

\definecolor{ink}{RGB}{32,79,135}
\definecolor{hot}{RGB}{163,59,26}
\tikzset{v/.style={circle,draw,fill=white,minimum size=5mm,inner sep=1pt},term/.style={v,fill=black},cut/.style={diamond,aspect=1,draw=black,fill=white,minimum size=3mm,inner sep=0pt},termcut/.style={cut,fill=black},arr/.style={-{Stealth[length=2mm]},thick},terminaledge/.style={draw=black,dashed,very thick},box/.style={draw=ink,fill=ink!5,rounded corners=3pt,align=center,inner sep=5pt}}
\tikzset{papergraph/.style={font=\small,v/.style={circle,draw=black,fill=white,minimum size=2.5mm,inner sep=0pt},term/.style={v,fill=black},cut/.style={diamond,aspect=1,draw=black,fill=white,minimum size=3mm,inner sep=0pt},termcut/.style={cut,fill=black},terminaledge/.style={draw=black,dashed,very thick},box/.style={draw=black,fill=white,rounded corners=3pt,align=center,inner sep=5pt},every label/.style={font=\scriptsize,inner sep=1pt}}}
\hypersetup{pdftitle={Deterministic Polynomial Kernels for Subset Feedback Vertex Set and Vertex Multiway Cut with Deletable Terminal Vertices},pdfauthor={Tian Bai and Mingyu Xiao},pdfsubject={Revision 10}}
\title{Deterministic Polynomial Kernels for Subset Feedback Vertex Set and Vertex Multiway Cut with Deletable Terminal Vertices}
\author{%
Tian Bai\\
\small University of Bergen\\
\small Bergen, Norway\\
\small \texttt{tian.bai@uib.no}
\and
Mingyu Xiao\\
\small University of Electronic Science and\\
\small Technology of China, Chengdu, China\\
\small \texttt{myxiao@uestc.edu.cn}
}
\date{}
\begin{document}
\maketitle
\vspace{-1.5em}

\begin{abstract}
We study two vertex deletion problems on undirected graphs with a specified set of terminal vertices.
Subset Feedback Vertex Set destroys all cycles containing a terminal vertex that is not deleted, and Vertex Multiway Cut separates every pair of terminal vertices that are not deleted.
Each problem has two versions, depending on whether terminal vertices may be deleted.
With the deletion budget $k$ as the parameter, we obtain the first deterministic polynomial kernels for three of the four problems.
Both versions of Subset Feedback Vertex Set admit kernels with $\bigO(k^{25})$ vertices and $\bigO(k^{28})$ edges.
Vertex Multiway Cut with deletable terminal vertices admits a kernel with $\bigO(k^{16})$ vertices and $\bigO(k^{17})$ edges.
None of these kernels increases the budget.

Our approach exploits a common property of minimum solutions that delete as many terminal vertices as possible.
Using approximate linear-algebraic representations of disjoint paths, we identify connected sets each containing only a few vertices of every such solution.
We can then either remove a vertex safely or recurse within a region with a substantially smaller external neighborhood.
By the way, we also give a randomized kernel with $\bigO(k^{7})$ vertices for Subset Feedback Vertex Set with deletable terminal vertices, improving the previous result of $\bigO(k^{9})$ vertices.
\end{abstract}

\section{Introduction}
Let $G$ be a finite simple undirected graph, $T\subseteq V(G)$ a set of terminal vertices, and $k$ a nonnegative integer.
In the input graph, we use the term \emph{terminal vertex} for each vertex of $T$.
Vertices outside $T$ are \emph{non-terminal vertices}.
For $S\subseteq V(G)$, let $G-S$ denote the graph obtained by deleting $S$ and all incident edges.
We study the following two problems.

\problem{Subset Feedback Vertex Set}{A graph $G$, a set of terminal vertices $T\subseteq V(G)$ and an integer $k\ge0$.}
{Is there a set $S\subseteq V(G)$ of size at most $k$ such that $G-S$ contains no cycle through a vertex of $T\setminus S$?}
\problem{Vertex Multiway Cut}{A graph $G$, a set of terminal vertices $T\subseteq V(G)$ and an integer $k\ge0$.}
{Is there a set $S\subseteq V(G)$ of size at most $k$ such that every connected component of $G-S$ contains at most one vertex of $T\setminus S$?}

We use the prefixes \textbf{D-} and \textbf{U-} for the versions with deletable and undeletable terminal vertices, respectively.
We abbreviate Subset Feedback Vertex Set and Vertex Multiway Cut as SFVS and VMWC.
D-SFVS and D-VMWC are the problems defined above.
U-SFVS and U-VMWC additionally require $S\subseteq V(G)\setminus T$.
In the literature, Subset Feedback Vertex Set is typically formulated as D-SFVS~\cite{Cygan,HK}, whereas Vertex Multiway Cut is often formulated as U-VMWC~\cite{KW,ESW}.
When $T=V(G)$, D-SFVS and D-VMWC specialize to Feedback Vertex Set and Vertex Cover, respectively.

We use $(G,T,k)$ to denote an instance of our problems.
A \emph{kernelization} maps an instance $(G,T,k)$ in polynomial time to an equivalent instance $(G',T',k')$ of the same problem whose size is bounded by a function of $k$.
A \emph{polynomial kernel} has size polynomial in $k$~\cite{book}.
For the unweighted graph problems studied here, we report kernel size in terms of the numbers of vertices and edges.
A randomized kernel may err with small probability.
A deterministic kernel always preserves the answer.
A fixed-parameter tractable (FPT) algorithm runs in time $f(k)N^{\bigO(1)}$, where $N$ is the input length and $f$ a computable function.

\subsection{Relationships between the four problems}
The deletion rule makes a difference even with one terminal vertex.
For D-SFVS with $T=\{a\}$, deleting $a$ suffices when $k\ge1$.
For U-SFVS with the same set of terminal vertices, $G-S$ contains no cycle through $a$ exactly when no two vertices of $N_{G}(a)\del S$ are connected in $G-(S\cup\{a\})$.
This is exactly D-VMWC on $G-a$ with set of terminal vertices $N_{G}(a)$.
Conversely, adding a new undeletable vertex adjacent to every terminal vertex of a D-VMWC instance yields this special case of U-SFVS.
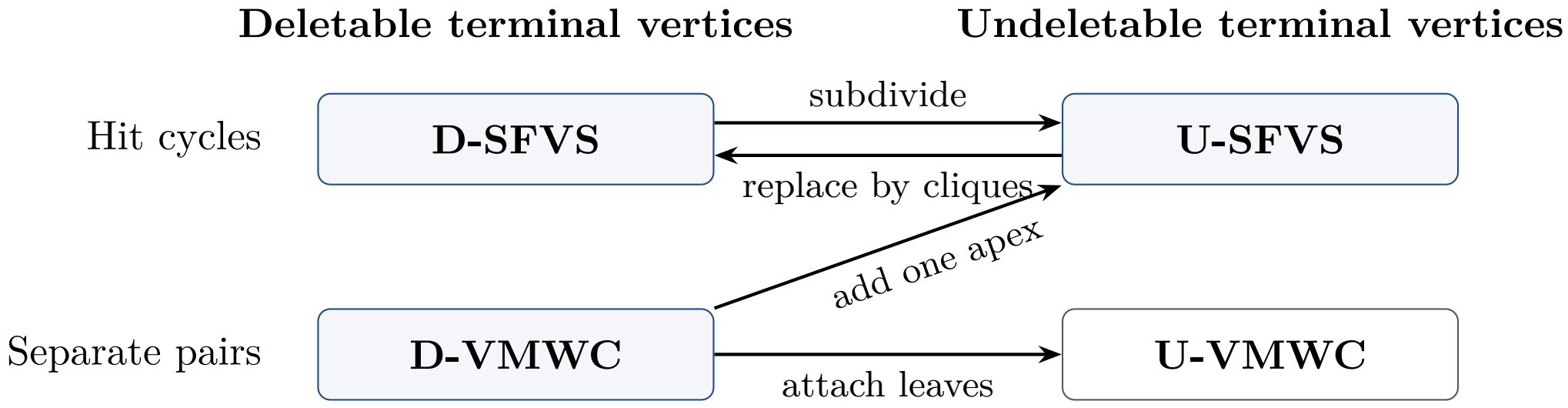
\begin{figure}[htbp]
\centering
\begin{tikzpicture}[font=\small]
\node[font=\small\bfseries] at (0,1) {Deletable terminal vertices};
\node[font=\small\bfseries] at (6.4,1) {Undeletable terminal vertices};
\foreach \name/\x/\y/\txt in {a/0/0/D-SFVS,b/6.4/0/U-SFVS,c/0/-1.85/D-VMWC}{
\node[box,minimum width=3.4cm,minimum height=.78cm] (\name) at (\x,\y) {\textbf{\txt}};}
\node[box,draw=black!65,fill=white,minimum width=3.4cm,minimum height=.78cm] (d) at (6.4,-1.85) {\textbf{U-VMWC}};
\draw[arr] (a.east)++(0,.14) -- node[above,font=\footnotesize]{subdivide} ([yshift=.14cm]b.west);
\draw[arr] ([yshift=-.14cm]b.west) -- node[below,font=\footnotesize]{replace by cliques} ([yshift=-.14cm]a.east);
\draw[arr] (c.east)--node[below,font=\footnotesize]{attach leaves}(d.west);
\draw[arr] (c.north east)--node[sloped,below,pos=.61,font=\footnotesize]{add one apex}(b.south west);
\node[anchor=east] at (-2.05,0) {Hit cycles};
\node[anchor=east] at (-2.05,-1.85) {Separate pairs};
\end{tikzpicture}
\caption{The four problems.
An arrow $A\to B$ denotes a polynomial-time reduction preserving the answer and the budget for $k\le |V(G)|$.
Shading indicates the three deterministic polynomial kernels proved here.
No claim is made about reductions in other directions.}\label{four}
\end{figure}

The lower horizontal arrow in \Cref{four} gives a reduction from D-VMWC to U-VMWC.
Attach a private leaf $t'$ to each original terminal vertex $t$, and take only the new leaves as terminal vertices.
Two such leaves are connected after deleting $S$ exactly when their original terminal vertices lie outside $S$ and are connected in $G-S$.
The equivalence of the two SFVS versions on general graphs was also observed in earlier work on protected vertices (vertices forbidden from deletion)~\cite{CHMZ,BX}.
\Cref{fourproof} gives the explicit constructions for the upper arrows.

All four reductions preserve or decrease $k$.
A polynomial kernel for the target problem of a reduction implies one for its source problem, by reducing the polynomial-size instance back to the original NP-complete problem.
This argument may increase the output budget, whereas our constructions do not.
In particular, a polynomial kernel for either SFVS version implies one for the other, and a polynomial kernel for U-VMWC would imply one for D-VMWC.

\subsection{Our results}
The randomized polynomial kernels of Kratsch and Wahlstr\"om~\cite{KW} for D-VMWC and Hols and Kratsch~\cite{HK} for D-SFVS rely on disjoint paths that can end in two copies of the same vertex.
The recent deterministic methods for selecting small families of disjoint-path candidates~\cite{KK,ESW} do not directly support this test.
Our approach identifies large connected sets that contain few deletions in every minimum solution satisfying a common tie-breaking rule.
\Cref{results} compares our results with the earlier results.
The concluding remarks also explain the structural obstruction to extending the method to U-VMWC.

\begin{theorem}\label{main}
D-SFVS and U-SFVS each admit a deterministic kernel with $\bigO(k^{25})$ vertices and $\bigO(k^{28})$ edges.
D-VMWC admits a deterministic kernel with $\bigO(k^{16})$ vertices and $\bigO(k^{17})$ edges.
In all three cases the output is an unweighted instance of the same problem with $0\le k'\le k$.
\end{theorem}

\begin{table}[htbp]
\centering
\setlength{\tabcolsep}{5.5pt}
\renewcommand{\arraystretch}{1.10}
\begin{tabular}{@{}lllccc@{}}\toprule
 & \multicolumn{2}{c}{Earlier kernels} & \multicolumn{3}{c}{This paper}\\
\cmidrule(lr){2-3}\cmidrule(lr){4-6}
Problem & Rand. vertices& Det. size& Rand. vertices & Det. vertices & Det. edges\\\midrule
D-SFVS & $\bigO(k^{9})$~\cite{HK} & --- & $\bigO(k^{7})$ & $\bigO(k^{25})$ & $\bigO(k^{28})$\\
U-SFVS & via D-SFVS~\cite{CHMZ,BX} & --- & --- & $\bigO(k^{25})$ & $\bigO(k^{28})$\\
D-VMWC & $\bigO(k^{3})$~\cite{KW} & --- & --- & $\bigO(k^{16})$ & $\bigO(k^{17})$\\
U-VMWC & $\bigO(k^{s+1})$~\cite{KW} & $k^{\bigO(\log k)}$~\cite{ESW} & --- & --- & ---\\
\bottomrule
\end{tabular}
\caption{Kernelization results.
In the randomized U-VMWC bound, $s$ denotes the fixed number of terminal vertices.
Rand. and det. stand for randomized and deterministic.
Dashes indicate that no separate bound is reported here.}\label{results}
\end{table}

\Cref{results} compares our bounds with the earlier results.
The concluding remarks explain the structural obstruction to extending the method to U-VMWC.

\subsection{Related work}
\paragraph{Feedback vertex sets.}
Burrage et al.~\cite{Burrage} established the existence of a polynomial kernel for Feedback Vertex Set.
Thomass\'e~\cite{Thomasse} obtained a kernel with at most $4k^{2}$ vertices, and Iwata~\cite{Iwata} improved it to at most $2k^{2}+k$ vertices and $4k^{2}$ edges in $\bigO(k^{4}|E(G)|)$ time.
Subset Feedback Vertex Set generalizes the problem by requiring only cycles through terminal vertices to be hit.
Large subgraphs with many cycles may therefore contain no deleted vertex, so the usual counting arguments for Feedback Vertex Set do not extend directly.

Cygan et al.~\cite{Cygan} and Kawarabayashi and Kobayashi~\cite{Kawa} independently established fixed-parameter tractability for D-SFVS.
Half-integral relaxations and branching then yielded single-exponential dependence on the budget~\cite{IWY}.
Lokshtanov, Ramanujan and Saurabh~\cite{LRS} gave algorithms with linear dependence on the input size, and Iwata, Yamaguchi and Yoshida~\cite{IYY} obtained a deterministic algorithm running in time $\bigO(4^{k} k(n+m))$, where $n=|V(G)|$ and $m=|E(G)|$.
For preprocessing, we use the $8$-approximation algorithm of Even, Naor and Zosin~\cite{ENZ}.

Hols and Kratsch~\cite{HK} obtained the first randomized polynomial kernel for D-SFVS in the equivalent formulation with a set $F$ of terminal edges, where a cycle is forbidden if it contains an edge of $F$.
Their deterministic preprocessing reduces $|F|$ to $\bigO(k^{4})$, followed by a randomized reduction to $\bigO(|F|^{2}k)$ vertices, giving $\bigO(k^{9})$ vertices overall.
We reduce $|F|$ to $\bigO(k^{3})$ and develop a new deterministic reduction of the resulting graph.

Casteigts et al.~\cite[Lemma 14]{CHMZ} established a reduction from Subset Feedback Vertex Set with protected (undeletable) vertices to D-SFVS that does not increase the budget.
Under the name Restricted Subset Feedback Vertex Set, Bai and Xiao~\cite{BX} studied U-SFVS, obtained quadratic kernels on chordal and split graphs, and noted the equivalence of the two deletion rules on general graphs.
The equivalence need not preserve restricted graph classes.
Here we study general graphs with the deletion budget as the sole parameter.

\paragraph{Vertex multiway cuts.}
The node-weighted version with undeletable terminal vertices admits a $(2-2/s)$-approximation for $s$ terminal vertices, based on a linear programming relaxation with half-integral optima due to Garg, Vazirani and Yannakakis~\cite{GVY}.
Important separators, introduced by Marx~\cite{MarxSep}, provide a fundamental tool in parameterized graph separation.
Cygan et al.~\cite{CPPW} gave a deterministic $\bigO(2^{k} n^{\bigO(1)})$-time algorithm for U-VMWC, and Iwata, Yamaguchi and Yoshida~\cite{IYY} obtained an algorithm running in time $\bigO(2^{k} k(n+m))$.

Kratsch and Wahlstr\"om~\cite{KW} gave randomized kernels with $\bigO(k^{3})$ vertices for D-VMWC and $\bigO(k^{s+1})$ vertices for U-VMWC with a fixed number $s$ of terminal vertices.
For U-VMWC, the dependence of the exponent on $s$ leaves open the case of unbounded $s$ when parameterized by $k$ alone.
Jansen, Pilipczuk and van Leeuwen~\cite{JPvL} obtained a deterministic polynomial kernel for U-VMWC on planar graphs.
The problem on general graphs has remained a prominent challenge~\cite{Jansen}.
Eiben, Sharma and Wahlstr\"om~\cite{ESW} recently obtained a deterministic quasi-polynomial kernel of size $k^{\bigO(\log k)}$.
Our polynomial kernel for D-VMWC uses a property of solutions that can fail in U-VMWC.

\paragraph{Matroid methods and derandomization.}
The representative-set method originated in work of Lov\'asz~\cite{Lovasz} and was introduced to parameterized algorithm design by Marx~\cite{Marx}.
Fomin et al.~\cite{FLPS} developed efficient construction algorithms.
A representative subfamily preserves all extension possibilities: whenever an independent set can be extended by a disjoint member of the original family while remaining independent, it can also be extended by a member of the subfamily.
Gammoids are matroids defined by vertex-disjoint paths from a set of sources~\cite{Perfect}.
Kratsch and Wahlstr\"om applied these tools to randomized kernels for Odd Cycle Transversal~\cite{KWOCT} and graph separation problems~\cite{KW}.
A central object is a small vertex set containing a minimum cut for every member of a family of requirements for separating terminal vertices.

Koana and Kumabe~\cite{KK} developed deterministic almost-multilinear representations of gammoids and obtained a deterministic polynomial kernel for Odd Cycle Transversal.
Each matroid element is represented by a subspace, and normalized dimensions approximate the ranks of all subsets simultaneously.
Eiben, Sharma and Wahlstr\"om~\cite{ESW} use these representations for deterministic representative families, degree reductions and sets covering small cuts.
Sheng and Xiao~\cite{SX} obtained a deterministic polynomial kernel for the edge-deletion version of Multiway Cut.

Our main lemma compares the increase in gammoid rank due to a connected set with the combined increases due to groups of other sets.
Approximate representations suffice to detect this gap deterministically.

\subsection{Technical overview}

We first express D-SFVS and D-VMWC in a common representation consisting of a graph $G$ with a set $T$ of terminal vertices.
For D-SFVS, we separate all edges incident with an input terminal vertex into a set $F$ of \emph{terminal edges} and let $G$ denote the graph remaining after their removal.
Redefining $T$ to be the set of endpoints of $F$ gives an instance of Edge Subset Feedback Vertex Set (\edgesfvs), whose solutions hit every cycle in $G+F$ containing a terminal edge.
For D-VMWC, $G$ and $T$ remain unchanged.
For either problem, whether $S$ is a solution depends only on the terminal vertices $T\del S$ and their connectivity in $G-S$.
For D-VMWC, each component of $G-S$ must contain at most one terminal vertex.
For \edgesfvs{}, contracting the components of $G-S$ and retaining the terminal edges whose endpoints lie outside $S$ must produce a forest.
Both problems can thus be viewed as imposing constraints on the partition of $T\del S$ induced by the connected components of $G-S$.

A natural idea is that if a non-terminal vertex $v$ does not belong to some minimum solution, we can safely remove $v$ and make its neighborhood a clique.
This is because, for any deletion set avoiding $v$, this operation preserves the connectivity among all remaining vertices in the ordinary graph.
In particular, to justify such a reduction, it suffices to identify a vertex avoided by just one minimum solution.
This allows us to focus on minimum solutions satisfying an additional extremal property.
We therefore consider a minimum solution $S$ maximizing $|S\cap T|$ among all minimum solutions, which we call a \emph{dominant solution}.
We prove that for every dominant solution $S$ and every nonempty $X\subseteq S\setminus T$, at least $|X|+2$ terminal components have a neighbor in $X$.
The proof relies on an exchange argument: otherwise, we could replace $X$ with at most $|X|$ terminal vertices outside $S$, contradicting the dominance of $S$.
The algorithm exploits this expansion property without computing a dominant solution.

The next key observation is that this expansion property can also be exploited locally.
Consider a set of non-terminal vertices separated from the rest of the graph by a small boundary.
Since every path from the interior to a terminal vertex must pass through the boundary, the boundary vertices can play the role of terminals in the local analysis.
This motivates a recursive approach based on the following notion of a region.
A \emph{region} is a vertex set $R=I\uplus B$ with \emph{interior} $I\subseteq V(G)\setminus T$ and \emph{boundary} $B$ containing all external neighbors of $I$ in $G$.
Write $b=|B|$.

Building on this local expansion property, we apply a recursive reduction starting from the root region $R=(V(G)\setminus T)\uplus T$.
For each region, the reduction either establishes that $|I|$ is bounded by a polynomial in $b$ or identifies a vertex in $I$ that some minimum solution avoids.
In the latter case, we can safely bypass this vertex and restart the reduction at the root.

\begin{figure}[!ht]
\centering
\begin{tikzpicture}[font=\small,mainbox/.style={box,text width=7.6cm,minimum height=.9cm},sidebox/.style={box,text width=2.5cm},secnote/.style={anchor=west,font=\footnotesize,align=left,text width=2.6cm,inner sep=1pt}]
\path[use as bounding box] (-8,-10.65) rectangle (8,1.65);
\node[mainbox] (r) at (0,0) {\mbox{Region $R=I\uplus B$ with boundary $|B| =b=k^{\bigO(1)}$}\\\mbox{Root: $I=V(G)\del T$, $B=T$}};
\node[sidebox] (small) at (-6.1,-1.1) {Return a size bound\\Kernel at the root};
\node[mainbox] (split) at (0,-2.3) {\mbox{Find $\bar{B}\supseteq B$, $|\bar{B}|=\bigO(b^{5})$}\\\mbox{Select $\bigO(b^{4})$ large components, size $\Omega(|R|/b^{13/2})$}};
\node[sidebox] (bypass) at (-6.1,-3.6) {Bypass a vertex\\Restart at root};
\node[mainbox] (select) at (0,-4.7) {\mbox{Select $D$ with boundary $\bigO(b^{2})$}\\\mbox{Contains $\bigO(b^{1/4})$ solution vertices}};
\node[mainbox] (cover) at (0,-6.45) {Compute a cut cover\\Choose a largest component $D'$};
\node[sidebox] (cutbypass) at (-6.1,-10) {Bypass in $D'$\\Restart at root};
\node[mainbox] (descent) at (0,-8.4) {\mbox{Compute a minimum $(D',N_{G}(D))$-separator $W$}\\\mbox{If $|W|\le\tau_{2}$, form $R'$ with $|B'|=\bigO(b^{1/4})$}};
\node[secnote] at (4.7,0) {Step 1};
\node[secnote] at (4.7,-2.3) {Step 2};
\node[secnote] at (4.7,-4.7) {Step 3};
\node[secnote] at (4.7,-6.45) {Step 4};
\node[secnote] at (4.7,-8.4) {Step 5};
\draw[thick] (r.south)--node[right=3pt,pos=.45,inner sep=0pt,font=\scriptsize]{$|R|\text{ vs. }\tau_{1}=\bigO(b^{16})$}(0,-1.1);
\draw[arr] (0,-1.1)--node[above=1pt,inner sep=0pt,font=\scriptsize]{$|R|\le\tau_{1}$}(small.east);
\draw[arr] (0,-1.1)--node[right=3pt,inner sep=0pt,font=\scriptsize]{$|R|>\tau_{1}$}(split.north);
\draw[thick] (split.south)--(0,-3.6);
\draw[arr] (0,-3.6)--node[above=1pt,inner sep=0pt,font=\scriptsize]{bypass found}(bypass.east);
\draw[arr] (0,-3.6)--(select.north);
\draw[arr] (select)--(cover);
\draw[arr] (cover)--(descent);
\draw[thick] (descent.south)--node[right=3pt,pos=.35,inner sep=0pt,font=\scriptsize]{$|W|\text{ vs. }\tau_{2}=\bigO(b^{1/4})$}(0,-10);
\draw[arr] (0,-10)--node[above=1pt,inner sep=0pt,font=\scriptsize]{$|W|>\tau_{2}$}(cutbypass.east);
\draw[arr,rounded corners=3pt,dash pattern=on 3pt off 2pt] (0,-10)--node[above=1pt,inner sep=0pt,font=\scriptsize]{$|W|\le\tau_{2}$}(8,-10)--(8,1.5)--(0,1.5)--(r.north);
\end{tikzpicture}
\caption{The five steps of the recursive reduction in \Cref{common}, after terminal preprocessing.
Here $k$ is the input budget, $D'$ is a largest component outside the cut cover, and the bound on solution vertices in $D$ holds for every dominant solution.
A zero splitting threshold, an empty graph outside the cut cover, or $I'=\varnothing$ also gives a size bound.
Local size bounds propagate to the root and yield a kernel of size $k^{\bigO(1)}$.
The dashed arrow recurses when $I'\ne\varnothing$; a bypass restarts at the root.}\label{road}
\end{figure}
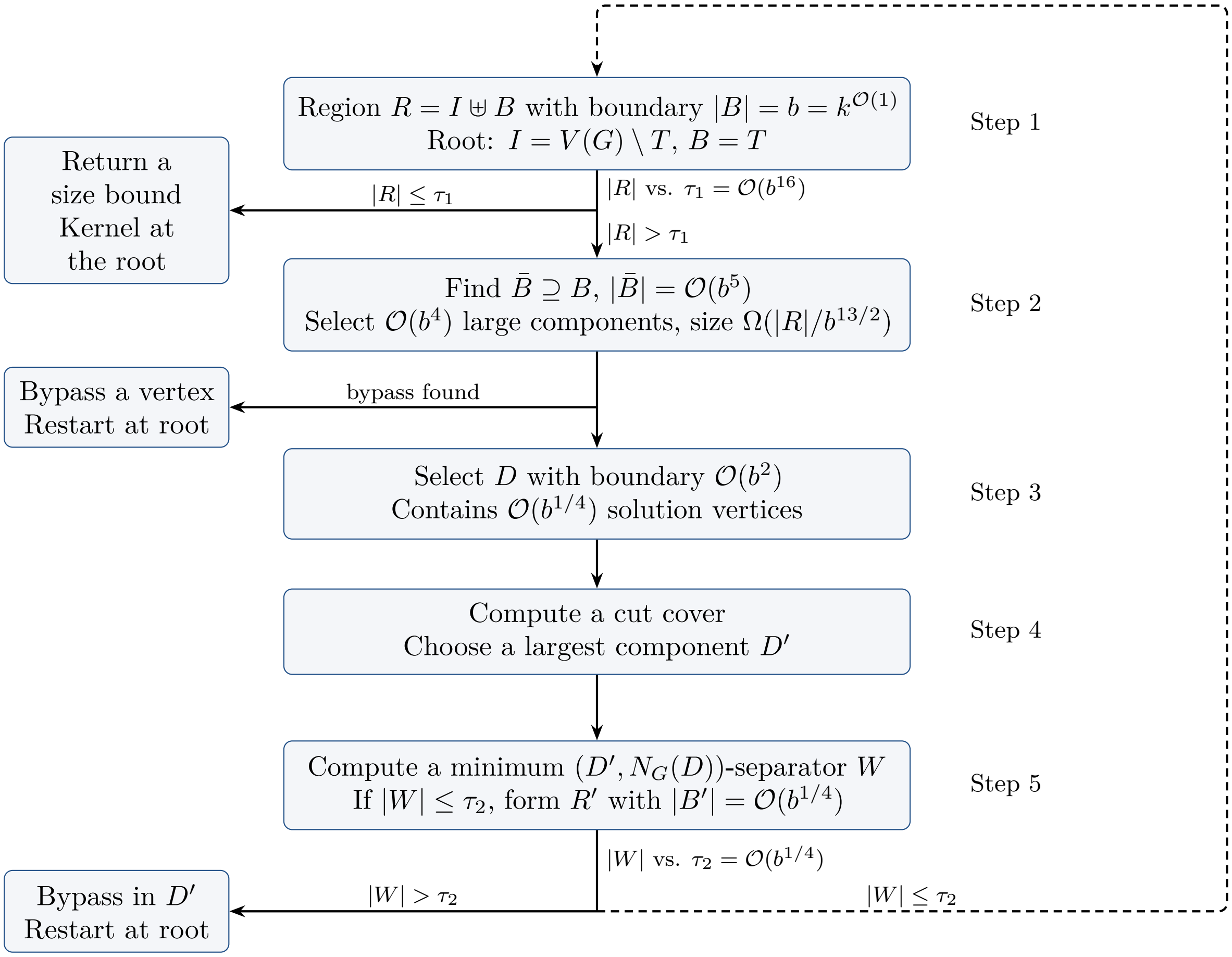

The recursive reduction consists of the following five steps, illustrated in \Cref{road} and described in detail in \Cref{common}.

\step{Preparing a region.}
If the current region has $|R|\le\tau_{1}=\bigO(b^{16})$ vertices, no further reduction is needed within this region.
Otherwise, our strategy is to find a sufficiently large subregion whose boundary is substantially smaller than $B$.
Applying the reduction recursively to this subregion allows us either to identify a vertex that can be safely bypassed or to derive a size bound for the current region.
The main difficulty is to ensure that the boundary shrinks sufficiently fast compared with the decrease in the size of the region.

\step{Splitting a region into large pieces.}
A natural starting point is to split the interior into many large connected sets that are pairwise nonadjacent, which we call \emph{pieces}.
Since a dominant solution contains only a bounded number of vertices in the region, it can contain many vertices in only a few of these pieces.
In \Cref{splitsec}, we show that we can either identify a vertex that can be safely bypassed or enlarge $B$ to a set $\bar{B}$ of size $\bigO(b^{5})$ such that $G[R]-\bar{B}$ contains sufficiently many large components.
More precisely, we obtain $\Theta(b^{4})$ pieces, each containing $\Omega(|R|/b^{13/2})$ vertices.
Together with the degree reduction from \Cref{pre}, this also ensures that sufficiently many of these pieces have boundary size $\bigO(b^{2})$.

\step{Finding a large piece with few deletions.}
Although a fixed dominant solution can contain many vertices in only a few pieces, different dominant solutions may concentrate their deletions in different pieces.
Our key observation is that we can efficiently identify a small collection of pieces accounting for all such possibilities.

For a threshold $s$, we say that a piece is \emph{heavy} for a solution $S$ if it contains at least $s$ vertices of $S$.
In \Cref{heavy}, we prove \Cref{pieces}, which allows us to compute a short list containing every piece that is heavy for at least one dominant solution.
Consequently, every piece outside the list contains fewer than $s$ vertices of every dominant solution.

The main idea is to distinguish a heavy piece from the other pieces by the number of disjoint paths it can receive from the boundary.
To this end, we group the pieces into buckets so that, for any dominant solution $S$ and any piece that is heavy for $S$, some bucket contains this piece while all other pieces in the bucket avoid $S$.
In an auxiliary directed graph, we contract the pieces and introduce copies of each contracted vertex with the same incoming arcs and no outgoing arcs.
We then consider a gammoid with source set $B$, in which the rank of a vertex set is the maximum number of vertex-disjoint paths from distinct sources to that set.

For a suitable auxiliary set $A$ depending on $S$, adding the copies of the heavy piece to $A$ increases its rank by at least $s-1$.
In contrast, the remaining pieces can be partitioned into at most $b$ groups such that adding all copies of the pieces in any one group increases the rank by at most one.
To amplify this difference, we use fourth tensor powers, exploiting the fact that the fourth tensor power of a $d$-dimensional space has dimension $d^{4}$.
For $s\ge 8b^{1/4}$, this makes the contribution of the heavy piece larger than the combined contribution of all competing groups after taking the quotient by the subspace representing $A$.
This allows us to compute the desired list deterministically without knowing either $A$ or $S$.

Applying this result to the pieces obtained in the preceding step, we find a piece $D$ with boundary size $\bigO(b^{2})$ that contains only $\bigO(b^{1/4})$ vertices of every dominant solution.

\step{Covering small separators.}
The piece $D$ contains few solution vertices, but its boundary may still be larger than the boundary of the current region.
To obtain a smaller boundary, we exploit the fact that only a small number of deletions is needed inside $D$ to separate the boundary vertices that must remain disconnected.

In \Cref{coversec}, we construct a \emph{cut cover}, a set containing a minimum separator for every pair of subsets of the closed neighborhood of the boundary, provided that the minimum separator is sufficiently small.
The construction also allows prescribed deletions of boundary vertices.
We then remove the cut cover from $G[D\cup N_{G}(D)]$ and choose a largest remaining component $D'$.

Ideally, we would like to argue that some minimum solution avoids $D'$ entirely, in which case we could safely bypass any vertex in $D'$.
However, the cut cover only guarantees the preservation of minimum separators between two sets, whereas a solution may need to separate several sets simultaneously.
We overcome this difficulty by showing that if a suitably chosen minimum solution intersects $D'$, then $D'$ can be separated from the boundary of $D$ by a small separator.

\step{Passing to a smaller boundary.}
We compute a minimum separator $W$ between $D'$ and $N_{G}(D)$ in $G[D\cup N_{G}(D)]$.
Using the local replacement argument from \Cref{framework}, we show that if $|W|$ exceeds $\tau_{2}=\bigO(b^{1/4})$, then some minimum solution avoids $D'$.
We can therefore safely bypass a vertex in $D'$ and restart the reduction at the root.

Otherwise, $W$ gives rise to a new region $R'=I'\uplus B'$ with $|B'|=\bigO(b^{1/4})$.
Since $D$ is sufficiently large and $D'$ is a largest component outside the cut cover, the new region is large enough for the recursive argument.
We establish this reduction in \Cref{local}, proving \Cref{region-reduction}.

The recursion follows only one subregion at a time.
Whenever a vertex is bypassed, the number of vertices decreases and we restart the reduction at the root.
Otherwise, the size bound obtained for the smaller region can be propagated back to the current region.
As shown in \Cref{framework}, the decrease in the boundary size is sufficient to establish the bound $|I|=\bigO(b^{16})$.

\paragraph{Expressing the size bound in the original budget.}
At the root, the preceding argument bounds the number of vertices by a polynomial in $|T|$.
It remains to bound $|T|$ in terms of the deletion budget $k$.

In \Cref{applications}, we show that a matching argument reduces the number of terminal vertices to $\bigO(k)$ for D-VMWC.
For \edgesfvs{}, we reduce the number of terminal edges to $\bigO(k^{3})$, and hence obtain $|T|=\bigO(k^{3})$.
Rather than applying the general size bound directly, we further exploit the deletion budget at the root by covering small separators and bounding the sum of the minimum separator sizes between the resulting components and the terminal vertices.
This yields the improved bound for D-SFVS stated in \Cref{main}.
Finally, the reduction between the two variants of SFVS transfers the result to U-SFVS.

\section{Preliminaries}\label{pre}

In this paper, we write $[\ell]=\{1,2,\ldots,\ell\}$.
All inputs are finite simple undirected graphs $G$ with the vertex set $V(G)$ and edge set $E(G)$.
Denote the number of vertices by $n=|V(G)|$ and the number of edges by $m=|E(G)|$.
We specify when a construction uses a multigraph or a digraph.

For a vertex set $U \subseteq V(G)$, write $G[U]$ for the induced subgraph, $G-U$ for $G[V(G)\setminus U]$, $N_{G}(U)$ for the external neighborhood, and $N_{G}[U]=U\cup N_{G}(U)$.
Write $N_{G}(v)$ for $N_{G}(\{v\})$ and $\reach_{G}(U)$ for the vertices reachable from $U$, including $U$, namely the union of all connected components of $G$ that intersect $U$.

For an edge set $F$, let $G-F$ denote the graph obtained by deleting only those edges.
For a multiset $F$ of edges with endpoints in $V(G)$, let $G+F$ denote the multigraph obtained by adding every copy in $F$ to $G$, retaining loops and parallel edges.
For $A,B\subseteq V(G)$, an $(A,B)$-separator is a vertex set meeting all paths from $A$ to $B$.
We allow deletion of endpoints and paths of length zero, so every separator contains $A\cap B$.
Its minimum size $\lambda_{G}(A,B)$ equals the maximum number of pairwise vertex-disjoint $(A,B)$-paths by Menger's theorem~\cite{Menger}.

\subsection{Changing the deletion rule for terminal vertices}\label{fourproof}
The two SFVS versions are polynomial-time interreducible~\cite{CHMZ,BX}.
We give explicit constructions to transfer the kernel bounds.

\begin{proposition}\label{equiv}
D-SFVS and U-SFVS admit polynomial-time reductions to each other without changing the budget when $k\le n$, and without increasing the budget otherwise.
The terminal vertices in each output can be made independent and of degree two.
\end{proposition}
\begin{proof}
\step{From D-SFVS to U-SFVS.}
Subdivide each edge incident with an original terminal vertex once.
The new vertices are precisely the undeletable terminal vertices.
The allowed deletion sets consist of original vertices, and a cycle passes through an original terminal vertex exactly when its subdivision passes through a new terminal vertex.

\step{From U-SFVS to D-SFVS.}
Write $U=V(G)\del T$.
If $G[T]$ contains a cycle, output a NO-instance consisting of $k+1$ disjoint triangles with one terminal vertex each for $k\le n$, or one such triangle with budget zero for larger $k$.
Otherwise, every component $C$ of $G[T]$ is a tree.
Retain $G[U]$.
For each edge $e=uv$ with $u\in U$ and $v\in C$, add a private path $u-a_{e}-p_{e}$.
Make the new vertices $p_{e}$ associated with each $C$ into a clique $P_{C}$, and take only the vertices $a_{e}$ as terminal vertices.
We call the vertices $p_{e}$ ports.
Distinct edges use distinct ports, even when several edges join the same vertex of $U$ to $C$ (\Cref{portfig}).
The construction in the forest case uses at most $|U|+2m$ vertices and $\bigO(m^{2})$ edges.
Including the NO-instance construction, the bounds are $\bigO(n+m)$ vertices and $\bigO(n+m^{2})$ edges.

\begin{figure}[htbp]
\centering
\begin{tikzpicture}[font=\small,v/.style={circle,draw=black,fill=white,minimum size=2.5mm,inner sep=0pt},term/.style={v,fill=black},every label/.style={font=\scriptsize,inner sep=1pt}]
\node[v,label={left:$v_{1}$}] (u) at (0,1.55) {}; \node[v,label={left:$v_{2}$}] (w) at (0,-.45) {};
\foreach \i/\y in {1/2.15,2/.85,3/-.45}{
\node[term,label={right:$t_{\i}$}] (t\i) at (2.1,\y) {};
\node[term,label={above:$t_{\i}$}] (a\i) at (8,\y) {};}
\node[v,label={left:$v_{1}$}] (uu) at (6,1.55) {}; \node[v,label={left:$v_{2}$}] (ww) at (6,-.45) {};
\node[v,label={right:$u_{1}$}] (p1) at ({8.8+sqrt(3)},1.85) {};
\node[v,label={below:$u_{2}$}] (p2) at (8.8,.85) {};
\node[v,label={right:$u_{3}$}] (p3) at ({8.8+sqrt(3)},-.15) {};
\draw (u)--(t1)--(t2)--(u) (t2)--(t3)--(w);
\draw (uu)--(a1) (uu)--(a2) (ww)--(a3) (p1)--(p2)--(p3)--(p1);
\foreach \i in {1,2,3}{\draw (a\i)--(p\i);}
\draw[arr] (3.2,.85)--(4.9,.85);
\node at (1,-1.15) {U-SFVS};
\node at (8.3,-1.15) {D-SFVS};
\end{tikzpicture}
\caption{Replacing a tree of terminal vertices.
Black circles are terminal vertices; white circles are non-terminal vertices.
Each original incidence becomes a private path to a distinct port, and the three ports form a clique.}\label{portfig}
\end{figure}
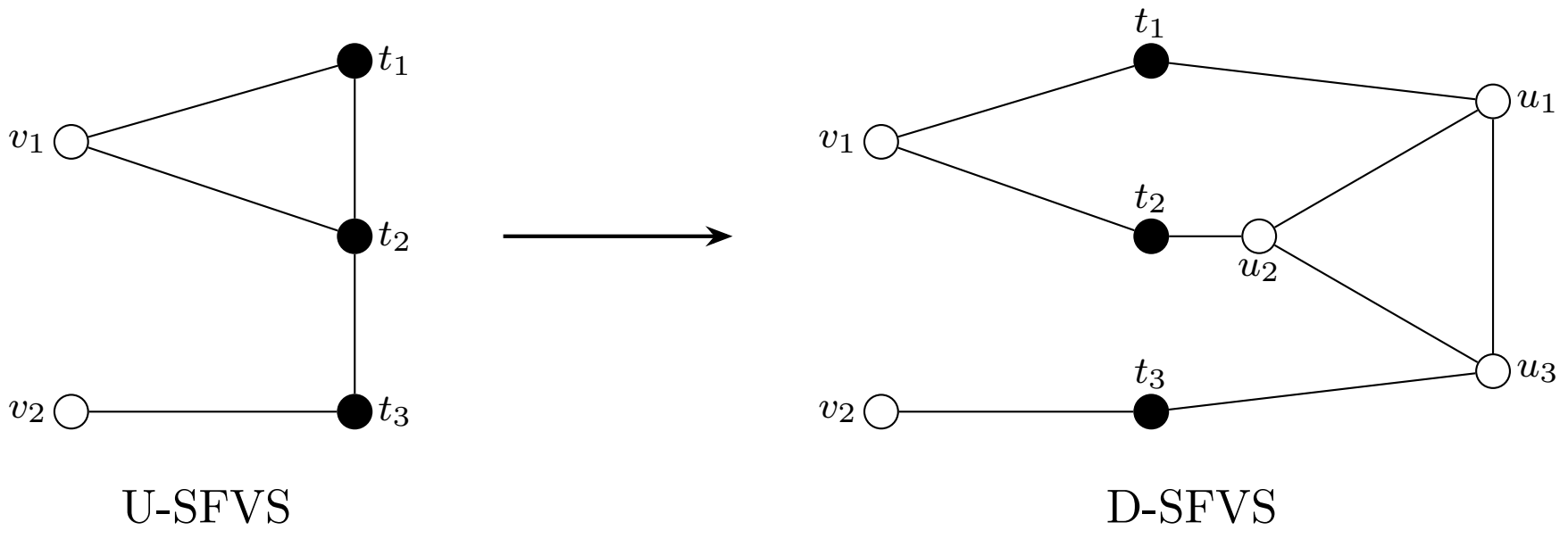

Let $G'$ denote the resulting graph.
For $S\subseteq U$, contract each tree component of $G[T]$ in $G-S$ and each nonempty port clique in $G'-S$, retaining the multiplicities of edges between contracted sets.
Suppress the degree-two vertices $a_{e}$ and discard the pendant subdivision vertices.
The resulting multigraphs agree up to isolated vertices.
A tree incidence in $G-S$ belongs to a cycle exactly when its endpoints remain connected after removing the incidence.
Contraction preserves this test, which applies equally to the corresponding path through $a_{e}$.
Since these tree components are acyclic, $S$ is a solution in one instance exactly when it is a solution in the other.

For an arbitrary solution $Y$ in $G'$, keep $Y\cap U$ and replace each deleted $a_{e}$ or $p_{e}$ by the outside endpoint $u$ of $e=uv$.
The resulting set $S$ satisfies $|S|\le |Y|$.
A forbidden cycle in $G-S$ would yield a cycle using a tree incidence in the contracted graph.
The resulting cycle lifts to a cycle in $G'-Y$ using the edges between the appropriate ports within each visited clique.
None of the new vertices used by this cycle belongs to $Y$, because their outside endpoints avoid $S$, contradicting that $Y$ is a solution.
\end{proof}

\subsection{A common formulation for D-VMWC and D-SFVS}\label{formulation}

In this paper, we treat the deletable versions of the two problems using a common framework of kernelization.
To achieve this, we use the edge-subset formulation of Subset Feedback Vertex Set described below.

Given a D-SFVS instance, let $F$ be the set of edges incident with an input terminal vertex, and call these edges \emph{terminal edges}.
Write the input graph as $G+F$, where $G$ consists of the non-terminal edges on the original vertex set, and let $T$ be the set of endpoints of $F$.
Hitting all cycles through the input terminal vertices is equivalent to hitting all cycles containing an edge of $F$, so this reduction preserves every solution and the budget.
Thus D-SFVS is equivalent to the following problem:
\problem{Edge Subset Feedback Vertex Set (\edgesfvs)}
{A graph $G$, a set of pairs of vertices $F \subseteq V(G) \times V(G)$ called terminal edges, and an integer $k\ge0$.}
{Is there a set $S\subseteq V(G+F)$ of size at most $k$ such that $(G+F)-S$ contains no cycle containing an edge of $F$?}

We mention that our definition of \edgesfvs{} differs slightly from that in related work~\cite{HK} for convenience in the arguments below.
In our definition, $G$ contains the non-terminal edges, while $F$ is supplied separately as a set of vertex pairs, and the full graph is $G+F$.
The edge terminal may be parallel to edges of $G$ or a loop, so it is allowed that $G+F$ is a multigraph.
Loops and pairs of parallel edges count as cycles.

To reduce \edgesfvs{} to D-SFVS, subdivide each non-loop terminal edge separately and replace each terminal loop at a vertex $v$ by a triangle on $v$ and two new vertices.
Take only the subdivision vertices and one new vertex of each triangle as terminal vertices.
Cycles through the new terminal vertices correspond exactly to cycles containing an edge of $F$.
Any deleted new vertex can be replaced by an original endpoint of the corresponding terminal edge without increasing the solution size.
The resulting graph is simple, has at most $|V(G)|+2|F|$ vertices and $|E(G)|+3|F|$ edges, and retains the budget $k$.
Consequently, a kernel for \edgesfvs{} yields a kernel for D-SFVS with the same budget and asymptotic total size.

For D-VMWC, we directly retain the input graph $G$ and terminal vertex set $T$, and regard $F$ as empty.

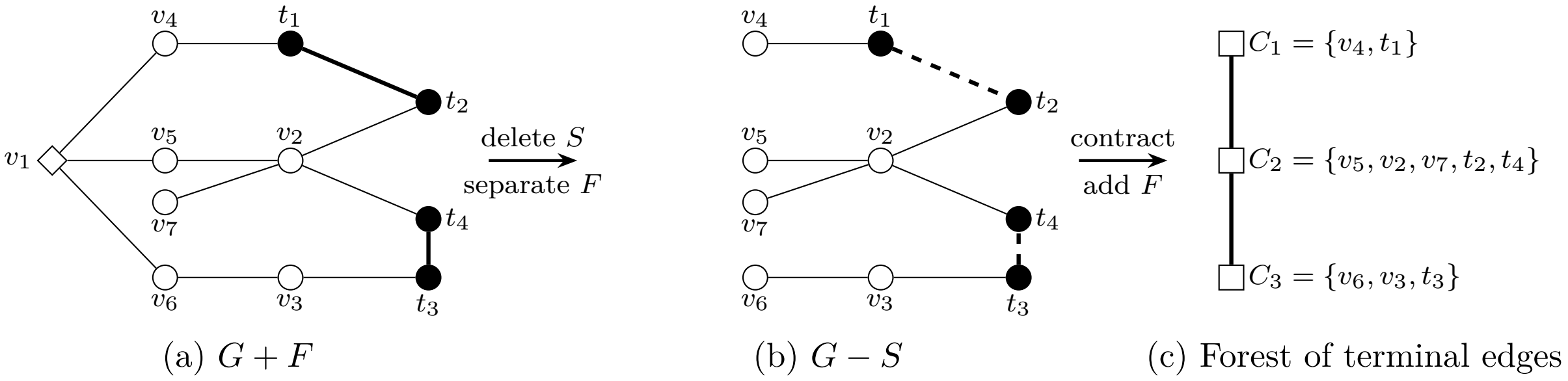
\begin{figure}[!
htbp]
\centering
\begin{tikzpicture}[papergraph]
\foreach \off/\id/\extra in {0/a/1,6/b/0}{
\begin{scope}[xshift=\off cm,x=.85cm,y=.85cm]
\node[v,label={above:$v_{4}$}] (v\id4) at (1.6,3) {};
\node[v,label={above:$v_{5}$}] (v\id5) at (1.6,1.6) {};
\node[v,label={below:$v_{6}$}] (v\id6) at (1.6,.2) {};
\node[v,label={below:$v_{7}$}] (v\id7) at (1.6,1.1) {};
\node[term,label={above:$t_{1}$}] (t\id1) at (3.1,3) {};
\node[v,label={above:$v_{2}$}] (v\id2) at (3.1,1.6) {};
\node[v,label={below:$v_{3}$}] (v\id3) at (3.1,.2) {};
\node[term,label={right:$t_{2}$}] (t\id2) at (4.75,2.3) {};
\node[term,label={right:$t_{4}$}] (t\id4) at (4.75,.9) {};
\node[term,label={below:$t_{3}$}] (t\id3) at (4.75,.2) {};
\draw (v\id4)--(t\id1) (v\id5)--(v\id2)--(t\id2);
\draw (v\id6)--(v\id3)--(t\id3) (v\id7)--(v\id2)--(t\id4);
\ifnum\extra=1\relax
\draw[terminaledge,solid] (t\id1)--(t\id2) (t\id3)--(t\id4);
\node[cut,label={left:$v_{1}$}] (v\id1) at (.25,1.6) {};
\draw (v\id1)--(v\id4) (v\id1)--(v\id5) (v\id1)--(v\id6);
\else
\draw[terminaledge] (t\id1)--(t\id2) (t\id3)--(t\id4);
\fi
\end{scope}}
\draw[arr] (4.65,1.36)--node[above,font=\scriptsize]{delete $S$}node[below,font=\scriptsize]{separate $F$}(5.55,1.36);
\draw[arr] (10.65,1.36)--node[above,font=\scriptsize]{contract}node[below,font=\scriptsize]{add $F$}(11.55,1.36);
\node[v,rectangle,label={right:$C_{1}=\{v_{4},t_{1}\}$}] (z1) at (12.2,2.55) {};
\node[v,rectangle,label={right:$C_{2}=\{v_{5},v_{2},v_{7},t_{2},t_{4}\}$}] (z2) at (12.2,1.36) {};
\node[v,rectangle,label={right:$C_{3}=\{v_{6},v_{3},t_{3}\}$}] (z3) at (12.2,.17) {};
\draw[terminaledge,solid] (z1)--(z2)--(z3);
\node at (2.1,-.65) {(a) $G+F$};
\node at (8.1,-.65) {(b) $G-S$};
\node at (13.45,-.65) {(c) Forest of terminal edges};
\end{tikzpicture}
\caption{Deleting a vertex set and contracting components.
Thin solid edges belong to $G$, and the thick edges are $F=\{t_{1}t_{2},t_{3}t_{4}\}$, drawn solid in panels (a) and (c) and dashed in panel (b).
For vertices of $G$, black fill indicates terminal vertices and white fill indicates non-terminal vertices; diamonds mark $S=\{v_{1}\}$.
Panel (b) shows $G-S$ after deleting $S$, with the separately stored edges of $F$ indicated by dashed lines.
The squares in panel (c) represent the components $C_{1}=\{v_{4},t_{1}\}$, $C_{2}=\{v_{5},v_{2},v_{7},t_{2},t_{4}\}$, and $C_{3}=\{v_{6},v_{3},t_{3}\}$ of $G-S$.
Contracting these components and adding the terminal edges in $F$ gives the path $C_{1}C_{2}C_{3}$, which is a forest.}\label{forest}
\end{figure}

For our common framework of kernelization, we henceforth work with D-VMWC and \edgesfvs{}.
For a fixed instance of either problem, whether a deletion set $S$ is a solution depends only on $S\cap T$ and the partition of $T\setminus S$ induced by connectivity in $G-S$.
After deleting $S$, contract each component of $G-S$ to a single vertex and retain only terminal edges in $F$, including loops and parallel edges created by the contraction.
In D-VMWC, the contracted vertices form an independent set, and $S$ is a solution exactly when each contracted vertex represents at most one terminal vertex.
In \edgesfvs{}, $S$ is a solution exactly when the resulting multigraph is a forest.
Indeed, for a terminal edge whose endpoints lie outside $S$, its endpoints are connected without that edge before contraction if and only if they are connected without it afterwards.
Consequently, in either problem, a solution remains a solution after deleting more terminal vertices or refining this partition, since these operations preserve singleton parts and cannot create cycles in a forest.
\Cref{forest} illustrates the forest criterion.

\subsection{Two algorithmic tools}\label{tools}
We introduce two algorithmic tools that will be used throughout the paper.
The first reduces the maximum degree of a graph while preserving the minimum cost of separating prescribed groups of vertices.
The second selects a small representative subfamily of candidate sets subject to disjoint-path constraints.
For completeness, we provide proofs of both results in \Cref{appendix}.

\textbf{Degree reduction.}
Let $G$ be a graph and $P\subseteq V(G)$.
A \emph{query} on $P$ consists of a set $P_{0}\subseteq P$ and a partition $\mathcal{P}$ of $P\del P_{0}$.
A set $Z\subseteq V(G)\del P_{0}$ is a solution to the query if no connected component of $G-(P_{0}\cup Z)$ contains vertices from two distinct parts of $\mathcal{P}$.
The cost of the solution is $|Z|$.
Thus vertices in $P_{0}$ are deleted for free, while deleting additional vertices of $P$ incurs a cost.

\begin{lemma}[Degree reduction; {\cite[Lemma 4.1 and its proof]{ESW}}]\label{degree-reduction}
Given a graph $G$ and a set $P\subseteq V(G)$, a deterministic polynomial-time algorithm constructs a graph $G'$ on $V(G)$ with maximum degree at most $2|P|$, preserving the minimum cost of every query on $P$.
\end{lemma}
If the maximum degree of $G$ exceeds $2|P|$, the algorithm also gives $|E(G')|<|E(G)|$.

\textbf{Representative families.}
A gammoid is a matroid on a specified set of vertices of a digraph with a specified source set.
A set of ground elements is independent if it can be reached from the sources by pairwise vertex-disjoint directed paths (a \emph{linkage}), allowing paths of length zero.
Unless stated otherwise, all vertices are ground elements.
The rank of a set is the maximum size of an independent subset.
In a uniform matroid of rank $u$, a set is independent if and only if it has size at most $u$.
In a direct sum of matroids, independence is tested separately in each summand.

For sets $X$ and $Y$ of ground elements, we say that $Y$ \emph{extends} $X$ if $X\cap Y=\varnothing$ and $X\cup Y$ is independent.
A subfamily $\widehat{\mathcal{F}}\subseteq\mathcal{F}$ of a family $\mathcal{F}$ of independent sets is \emph{representative} if, for every independent set $X$, whenever some member of $\mathcal{F}$ extends $X$, some member of $\widehat{\mathcal{F}}$ extends $X$.

Fix $j\in\{1,2\}$ and a rank-$b$ gammoid specified by its digraph, source set, and ground set.
Let $\mathcal{M}$ be the direct sum of $j$ copies of this gammoid and a rank-$u$ uniform matroid with an explicitly given ground set, using pairwise disjoint ground sets.

\begin{lemma}[Representative families; {\cite[Lemma 7.1]{ESW}}]\label{representative-families}
Given an explicit family $\mathcal{F}$ of independent sets in $\mathcal{M}$, each containing exactly one element from each summand, a representative subfamily $\widehat{\mathcal{F}}\subseteq\mathcal{F}$ of size at most $2b^{j}u$ can be computed in deterministic polynomial time.
\end{lemma}
In particular, every member of $\mathcal{F}$ that is the unique extension of some independent set belongs to $\widehat{\mathcal{F}}$.

\section{Kernelization Based on Region Recursion}\label{framework}

In this section, we propose our kernelization framework based on region recursion.
We first analyze a structural property of dominant solutions for both problems in \Cref{expand}, and then introduce the notion of regions and admissible sets in \Cref{regions}.
Next, we present the local replacement argument in \Cref{replacement} and the recursive reduction in \Cref{common}.
Finally, we show how to use the budget at the top level in \Cref{budget}.

\subsection{Dominant solutions and the global expansion condition}
A \emph{solution} satisfies the graph condition regardless of its size.
A minimum solution is a solution of minimum size.

Call a solution $S$ \emph{dominant} if it minimizes $|S|$ and, subject to that, maximizes $|S\cap T|$.
The \emph{terminal components} $\C_{G-S}$ are the components of $G-S$ meeting $T$.
For $X\subseteq S$, let $\N_{G-S}(X)$ be those components of $\C_{G-S}$ with a neighbor in $X$.

\begin{lemma}[{\cite{KW,HK}}]\label{expand}
If $S$ is a dominant solution, then every nonempty set $X\subseteq S\del T$ has a neighbor in at least $|X|+2$ terminal components of $G-S$, that is,
\begin{equation}\label{eq:global-expansion}
 |\N_{G-S}(X)|\ge |X|+2.
\end{equation}
\end{lemma}

\begin{proof}
Put $\ell=|\N_{G-S}(X)|$.
If $\ell=0$, then $X$ has no neighbor in any terminal component of $G-S$, so $S\setminus X$ is a smaller solution, a contradiction.
Hence $\ell\ge1$.

We first restore the vertices of $X$ by replacing the deletion set $S$ with $S\setminus X$, and consider the minimum number of additional vertex deletions needed to obtain a solution.
In D-VMWC, each component in $\N_{G-S}(X)$ contains exactly one terminal vertex, and deleting all but one of these $\ell$ terminal vertices suffices.
This leads to $\ell - 1 \geq |X|$ since $S$ is a minimum solution.
Note that $S$ is a dominant solution, so $|S\cap T|$ is maximized among all minimum solutions.
Hence, the above equality must be strict, which implies $\ell \geq |X| + 2$.

In \edgesfvs{}, replacing $S$ with $S\setminus X$ adds no terminal edge, since $X\cap T=\varnothing$.
We obtain a multigraph by contracting the components of $G-S$ and retaining all terminal edges whose endpoints lie outside $S$, including loops and parallel edges created by the contraction.
Since $S$ is a solution, this multigraph is a forest.
In this forest, restoring $X$ may identify the $\ell$ vertices corresponding to $\N_{G-S}(X)$ with one another and with isolated vertices corresponding to components containing no terminal vertex.
At most $\ell-1$ identifications between these $\ell$ vertices are needed, while identifying an isolated vertex with another vertex creates no cycle.
After each identification, deleting at most one terminal edge suffices to obtain a forest again.
Deleting one endpoint of each of these terminal edges therefore gives a solution using at most $\ell-1$ additional vertices of $T\setminus S$, since further splitting components formed by non-terminal edges and deleting terminal edges preserve acyclicity.
As in D-VMWC, minimality gives $\ell-1\ge |X|$, and equality contradicts dominance because all additional deleted vertices are terminal vertices.
Hence, $\ell\ge |X|+2$.
\end{proof}

\Cref{expand} establishes a common structural property of dominant solutions to D-VMWC and \edgesfvs{}, which we call the \emph{global expansion condition}.

\begin{definition}[Global expansion condition]
A set $S\subseteq V(G)$ satisfies the \emph{global expansion condition} if $|\N_{G-S}(X)|\ge |X|+2$ for every nonempty $X\subseteq S\del T$.
\end{definition}

\subsection{Regions and admissible sets}\label{regions}
A \emph{region} is a vertex set $R$ with a specified decomposition $R=I\uplus B$, where $I\subseteq V(G)\del T$ and $N_{G}(I)\subseteq B\subseteq V(G)\del I$.
We call $I$ its \emph{interior} and $B$ its \emph{boundary}.
The interior need not be connected.
We take $G[R]$ as the associated local graph.

\begin{figure}[!htbp]
\centering
\begin{tikzpicture}[papergraph]
\draw[dashed,rounded corners] (-.65,-.55) rectangle (3.55,3.9);
\draw[densely dotted,rounded corners] (-.35,-.3) rectangle (2.15,3.45);
\node[anchor=east,inner sep=1pt] at (-.8,3.65) {$R$};
\node at (.9,3.65) {$I$};
\node at (3.1,3.65) {$B$};
\node[cut,label={left:$v_{1}$}] (regionx) at (.25,1.6) {};
\node[v,label={above:$v_{4}$}] (regiona) at (1.6,3) {};
\node[v,label={above:$v_{5}$}] (regionb) at (1.6,1.6) {};
\node[v,label={below:$v_{6}$}] (regionc) at (1.6,.2) {};
\node[v,label={below:$v_{7}$}] (regiond) at (1.6,1.1) {};
\node[term,label={above:$t_{1}$}] (regiont) at (3.1,3) {};
\node[v,label={above:$v_{2}$}] (regionp) at (3.1,1.6) {};
\node[v,label={below:$v_{3}$}] (regionq) at (3.1,.2) {};
\node[term,label={above:$t_{2}$}] (regionouta) at (4.75,2.3) {};
\node[term,label={above:$t_{4}$}] (regionoutc) at (4.75,.9) {};
\node[term,label={below:$t_{3}$}] (regionoutb) at (4.75,.2) {};
\draw (regionx)--(regiona)--(regiont) (regionx)--(regionb)--(regionp)--(regionouta);
\draw (regionx)--(regionc)--(regionq)--(regionoutb) (regiond)--(regionp)--(regionoutc);
\draw[arr] (5.3,1.6)--node[above,font=\scriptsize]{delete $Z=\{v_{1}\}$}(7.65,1.6);
\begin{scope}[xshift=8cm]
\draw[dashed,rounded corners] (1.15,2.55) rectangle (3.55,3.9);
\draw[dashed,rounded corners] (1.15,.6) rectangle (3.55,2.05);
\draw[dashed,rounded corners] (1.15,-.55) rectangle (3.55,.45);
\node at (.45,3) {$C_{1}\cap R$};
\node at (.45,1.6) {$C_{2}\cap R$};
\node at (.45,.2) {$C_{3}\cap R$};
\node at (3.1,3.65) {$B$};
\node[v,label={above:$v_{4}$}] (locala) at (1.6,3) {};
\node[v,label={above:$v_{5}$}] (localb) at (1.6,1.6) {};
\node[v,label={below:$v_{6}$}] (localc) at (1.6,.2) {};
\node[v,label={below:$v_{7}$}] (locald) at (1.6,1.1) {};
\node[term,label={above:$t_{1}$}] (localt) at (3.1,3) {};
\node[v,label={above:$v_{2}$}] (localp) at (3.1,1.6) {};
\node[v,label={below:$v_{3}$}] (localq) at (3.1,.2) {};
\draw (locala)--(localt) (localb)--(localp)--(locald) (localc)--(localq);
\end{scope}
\node at (2,-1) {(a) $R=I\uplus B$ in $G$};
\node at (10.35,-1) {(b) $G[R]-Z$};
\end{tikzpicture}
\caption{A region and the admissible set $Z=S\cap R=\{v_{1}\}$.
Only the graph $G$ of non-terminal edges is shown.
The dashed frame in panel (a) encloses $R$, the dotted frame encloses $I$, and $B=\{t_{1},v_{2},v_{3}\}$.
Black fill indicates terminal vertices, white fill indicates non-terminal vertices, and diamonds mark $Z$.
The vertex $v_{7}$ is isolated in $G[I]$, so the interior is not connected.
In panel (b), the three components $C_{1}\cap R,C_{2}\cap R,C_{3}\cap R$ all meet $B$ and each contains a neighbor of $v_{1}$ in $G[R]$.
Thus the only nonempty choice $X=\{v_{1}\}$ has neighbors in $3=|X|+2$ such components.}\label{regionfig}
\end{figure}
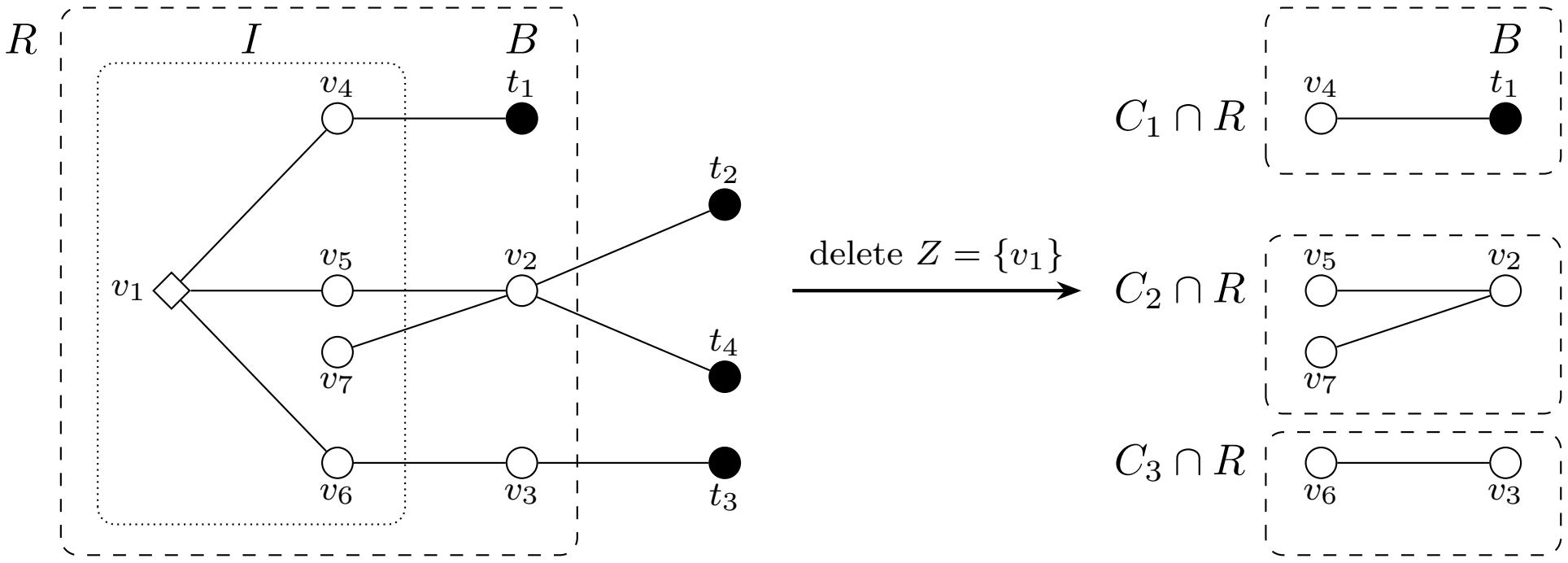

We call $Z\subseteq R$ \emph{admissible} for the region $R$ if every nonempty $X\subseteq Z\del B$ has neighbors in at least $|X|+2$ distinct components of $G[R]-Z$ meeting $B$.
In particular, $|Z|\le |B|$, and if $Z\del B\ne\varnothing$, then $|Z|\le |B|-2$.
If $Z\subseteq B$, the first bound is immediate.
Otherwise, apply the condition with $X=Z\del B$ to obtain $|Z\del B|+2\le|B\del Z|$, since distinct components of $G[R]-Z$ meeting $B$ contain distinct vertices of $B\del Z$.
Adding $|Z\cap B|$ gives $|Z|+2\le|B|$.
\Cref{regionfig} illustrates a region and an admissible set.

\begin{lemma}\label{inherit}
Let $S\subseteq V(G)$ satisfy the global expansion condition.
Then $Z=S\cap R$ is admissible for any region $R$.
In particular, the restriction of every dominant solution to $R$ is admissible.
\end{lemma}
\begin{proof}
For any nonempty $X\subseteq Z\del B$, the assumption gives $|\N_{G-S}(X)|\ge |X|+2$, since $X\subseteq S\del T$.
In each component of $G-S$ counted by the inequality, follow a path from a neighbor of $X$ to a terminal vertex, stopping at its first vertex of $B$.
This gives a distinct local component of $G[R]-Z$ meeting $B$ and adjacent to $X$ for each counted global component.
\end{proof}

\Cref{inherit} shows that any set satisfying this condition has an admissible restriction to every region.
Combining \Cref{expand} with the global expansion condition, we conclude that the restriction of every dominant solution to any region is admissible.

\subsection{Local replacement}\label{replacement}
Fix a solution $S \subseteq V(G)$ and a region $R=I\uplus B$.
We consider the partition $(B \cap S, B \setminus S)$ of the boundary vertices of $R$.
Since interior vertices are non-terminal and they are not adjacent to vertices outside $R$, replacing $S\cap I$ with a set $Z\subseteq R\setminus(S\cap B)$ gives a solution $(S\setminus I)\cup Z$, provided that boundary vertices in different components of $G[R]-S$ do not become connected inside $R$.
If $S$ is dominant and $|Z|\le |S\cap I|$, this gives another dominant solution, since no deleted terminal vertex is restored.

\begin{figure}[!htbp]
\centering
\begin{tikzpicture}[papergraph]
\foreach \off/\id/\sone/\stwo in {0/a/cut/v,6.7/b/v/cut}{
\begin{scope}[xshift=\off cm]
\draw[dashed,rounded corners] (-.65,-.55) rectangle (3.55,3.9);
\draw[densely dotted,rounded corners] (-.35,-.3) rectangle (2.15,3.45);
\node[anchor=east,inner sep=1pt] at (-.8,3.65) {$R$};
\node at (.9,3.65) {$I$};
\node at (3.1,3.65) {$B$};
\node[\sone,label={left:$v_{1}$}] (q\id1) at (.25,1.6) {};
\node[v,label={above:$v_{4}$}] (q\id4) at (1.6,3) {};
\node[v,label={above:$v_{5}$}] (q\id5) at (1.6,1.6) {};
\node[\stwo,label={below:$v_{6}$}] (q\id6) at (1.6,.2) {};
\node[v,label={below:$v_{7}$}] (q\id7) at (1.6,1.1) {};
\node[term,label={above:$t_{1}$}] (qt\id) at (3.1,3) {};
\node[\stwo,label={above:$v_{2}$}] (q\id2) at (3.1,1.6) {};
\node[v,label={below:$v_{3}$}] (q\id3) at (3.1,.2) {};
\draw (q\id4)--(qt\id);
\end{scope}}
\draw[densely dotted] (qa1)--(qa4) (qa1)--(qa5) (qa1)--(qa6);
\draw (qa5)--(qa2) (qa6)--(qa3) (qa7)--(qa2);
\draw (qb1)--(qb4) (qb1)--(qb5);
\draw[densely dotted] (qb1)--(qb6) (qb5)--(qb2) (qb6)--(qb3) (qb7)--(qb2);
\draw[arr] (4.05,1.6)--node[above,font=\scriptsize]{$S\cap I\to Z$}node[below,font=\scriptsize]{$S\cap B=\varnothing$}(5.5,1.6);
\node at (1.45,-.95) {$\{t_{1}\},\ \{v_{2}\},\ \{v_{3}\}$};
\node at (8.15,-.95) {$\{t_{1}\},\ \{v_{3}\}$};
\node at (1.45,-1.45) {(a) $S\cap I=\{v_{1}\}$};
\node at (8.15,-1.45) {(b) $Z=\{v_{2},v_{6}\}$};
\end{tikzpicture}
\caption{Local replacement in a region.
Here $S\cap B=\varnothing$, $S\cap I=\{v_{1}\}$, and the replacement set is $Z=\{v_{2},v_{6}\}$.
Diamonds mark deleted vertices, and dotted edges have a deleted endpoint.
The three parts of $B\del S$ on the left are $\{t_{1}\},\{v_{2}\},\{v_{3}\}$.
On the right, $v_{2}$ is deleted and $t_{1}$ remains disconnected from $v_{3}$.
Thus $S'=(S\del I)\cup Z$ is a solution, with $|S'|=|S|+1$.}\label{queryfig}
\end{figure}
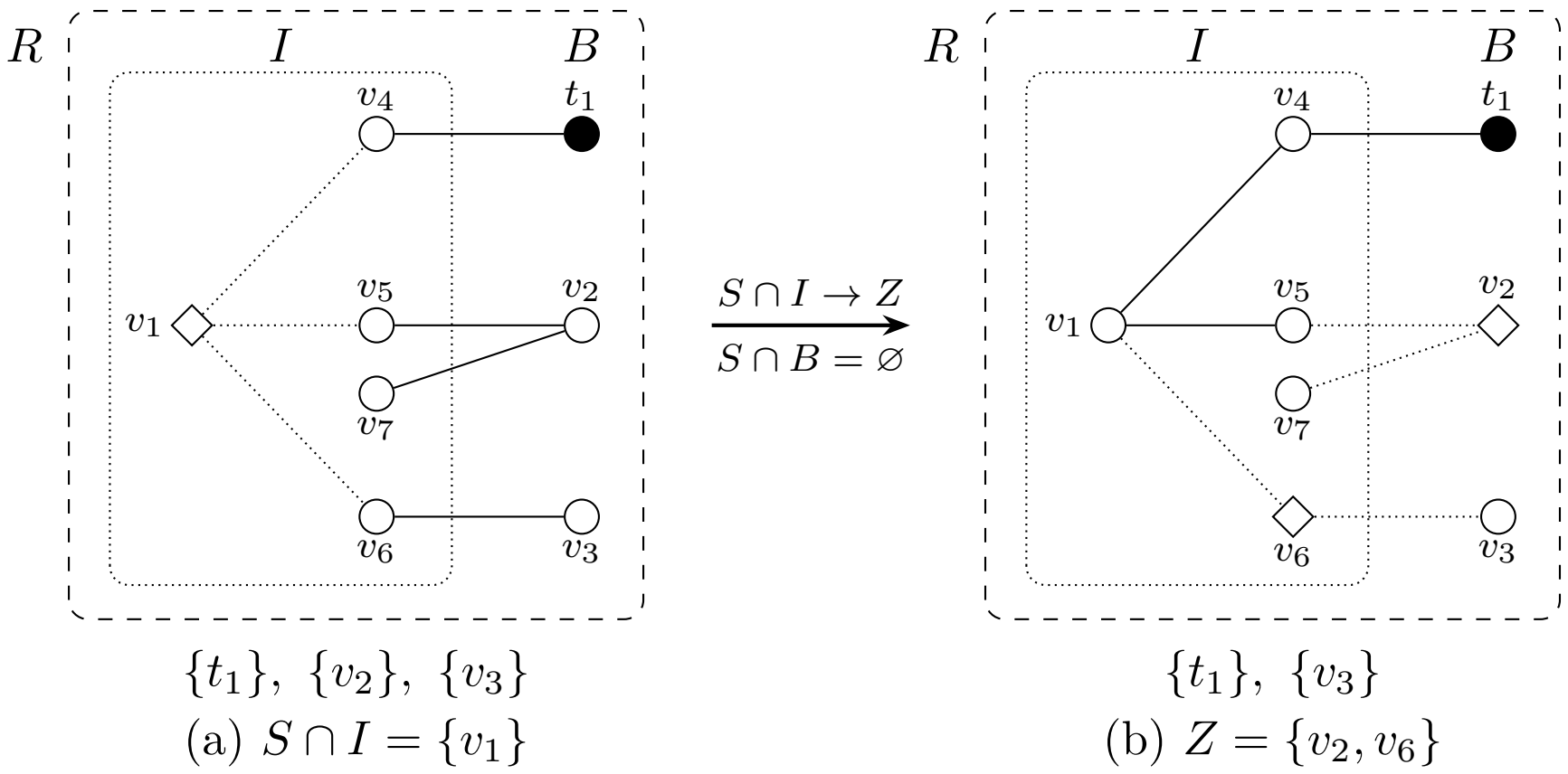

The replacement may delete additional boundary vertices, as illustrated in \Cref{queryfig}.
The following lemma formalizes this replacement argument.

\Needspace{9\baselineskip}
\begin{lemma}\label{replace}
Let $S$ be a solution and $R=I\uplus B$ a region.
Replace $G[R]$ by a graph on $R'=I'\uplus B$, where $I'\cap(V(G)\del I)=\varnothing$, keeping $T$, the exterior, and the terminal edges unchanged, and denote the resulting graph by $G'$.
If $Z\subseteq R'\del(S\cap B)$ is such that no component of $G'[R']-((S\cap B)\cup Z)$ contains boundary vertices from distinct components of $G[R]-S$, then $S'=(S\del I)\cup Z$ is a solution to the new instance, with $|S'|=|S|-|S\cap I|+|Z|$.
\end{lemma}
\begin{proof}
Assign the edges of $G[R]$ to the local graph and the remaining non-terminal edges to the exterior.
Since $I'$ contains no terminal vertex, any path between terminal vertices in $G'-S'$ splits into exterior paths and local traversals in $G'[R']-S'$.
Each local traversal has endpoints in the same component of $G[R]-S$, and hence can be replaced by a path in $G[R]-S$.
The resulting walk connects the same terminal vertices in $G-S$.
Thus the partition of the remaining terminal vertices in $G'-S'$ refines that in $G-S$.
No deleted terminal vertex is restored and the terminal edges are unchanged, so $S'$ is a solution by \Cref{formulation}.
The size formula follows from $Z\cap(S\del I)\subseteq Z\cap(S\cap B)=\varnothing$.
\end{proof}
For $G'=G$ and $R'=R$, if $S$ is dominant, then $S\cap I$ has minimum size among the sets $Z$ allowed in \Cref{replace}.
In this case, a replacement of the same size retains all deleted terminal vertices and gives another dominant solution.
If a replacement of the local graph preserves the minimum cost of every boundary query, then \Cref{replace}, applied in both directions, shows that the minimum solution size of the full instance is preserved.
In particular, by \Cref{degree-reduction}, we may replace $G[R]$ with a graph on the same vertex set of maximum degree at most $2|B|$, preserving the minimum solution size of the full instance.
For \edgesfvs{}, the terminal edges remain unchanged.
After a change to $G$, we restart at the root.

\subsection{The recursive reduction}\label{common}
We combine the following lemmas into a recursive reduction.
Each descent either modifies $G$ and restarts or bounds the interior size without modifying the graph.
A \emph{safe reduction} preserves the answer to the decision problem at the current budget.

\begin{ruleenv}[Bypass]\label{bypass}
If some minimum solution avoids $v\notin T$, complete $N_{G}(v)$ to a clique and remove $v$, leaving $k$ unchanged.
\end{ruleenv}
\begin{proof}
For any deletion set $S$ avoiding $v$, shortening and expanding walks shows that connectivity among the vertices of $V(G)\del(S\cup\{v\})$ is unchanged.
This operation cannot create a cheaper solution and is safe when some minimum solution avoids $v$.
For \edgesfvs{}, keep terminal edges separate.
\end{proof}
We will certify the condition of \Cref{bypass} without computing a minimum solution.

Fix a region $R=I\uplus B$ with local graph $G[R]$ and $b=|B|\ge1$.
We seek a single list of pieces valid for all admissible sets.
For $\alpha\in\{1,2\}$, let $s_{\alpha}=\lceil8b^{\alpha/4}\rceil$, and call a piece $D\subseteq R\del B$ \emph{heavy} for an admissible set $Z$ if $|Z\cap D|\ge s_{\alpha}$.

\newcommand{\piecesstatement}{%
For each $\alpha\in\{1,2\}$, given pairwise disjoint connected sets $D_{1},\ldots,D_{\ell}\subseteq R\del B$ with no edges between distinct sets, a deterministic polynomial-time algorithm computes a list $\mathcal I\subseteq[\ell]$ of fewer than $16b^{5-\alpha}$ indices such that
\[
 \forall Z\text{ admissible}\quad\forall i\in [\ell]\del\mathcal I,
 \qquad |Z\cap D_{i}|<s_{\alpha}.
\]
}
\begin{lemma}\label{pieces}
\piecesstatement
\end{lemma}
\Cref{pieces} is proved in \Cref{heavy}.

The list contains the index of every piece heavy for some admissible set.
\Cref{thresholds} summarizes the two applications in \Cref{local}.

\begin{table}[!
htbp]\centering\small
\begin{tabular}{@{}clll@{}}\toprule
$\alpha$ & Threshold & List size & Use\\\midrule
$2$ & $\lceil8\sqrt b\rceil$ & $<16b^{3}$ & Bound the cost of splitting a component\\
$1$ & $\lceil8b^{1/4}\rceil$ & $<16b^{4}$ & Select a piece for recursion\\\bottomrule
\end{tabular}
\caption{The two applications of \Cref{pieces}.}\label{thresholds}
\end{table}

Using \Cref{pieces}, we obtain the following region reduction.
\newcommand{\regionreductionstatement}{%
Let $R=I\uplus B$ be a region with $b=|B|>128$ such that the maximum degree of $G[R]$ is at most $2b$ and every component of $G[R]$ meets $B$.
In deterministic polynomial time, we can obtain one of the following outcomes:
\begin{enumerate}
\item a vertex $v\in I$ that can be safely bypassed;
\item a bound $|R|=\bigO(b^{12})$;
\item a region $R'=I'\uplus B'$ in the unchanged graph with $I'\ne\varnothing$ such that
\[
 b'=|B'|<24b^{1/4}<b,\qquad
 |R|\le C_{0}b^{12}+C_{0}b^{47/4}|R'|,
\]
where $C_{0}$ is an absolute constant.
\end{enumerate}
}
\begin{lemma}[Region reduction]\label{region-reduction}
\regionreductionstatement
\end{lemma}
\Cref{region-reduction} is proved in \Cref{local}.

Repeatedly applying \Cref{region-reduction} yields the following proposition.
For $b\ge1$, put $\tau_{1}=b^{16}$.
\begin{proposition}\label{region}
Given a region $R=I\uplus B$ with $b=|B|$, a deterministic polynomial-time routine either finds a safe reduction of the global graph or certifies $|I|=\bigO(b^{16})$.
\end{proposition}

\begin{proof}
We describe the reduction for a region $R=I\uplus B$ with $b=|B|$, following the five steps in \Cref{road}.
A \emph{small outcome} means that we have bounded the size of the current interior without changing $G$.
In a recursive call, we pass this bound back to the parent region.
Whenever a reduction changes $G$, we instead restart at the root.

\paragraph{Step 1. Preparing a region.}
We first ensure that every component of $G[R]$ meets $B$ and that the maximum degree of $G[R]$ is at most $2b$.
The first condition lets us reach every piece from the boundary, while the second will let us bound the number of edges leaving the pieces.

If $I=\varnothing$, return a small outcome.
Any component of $G[R]$ disjoint from $B$ is a component of $G$ containing no terminal vertex, so we can remove it.
If a vertex of $G[R]$ has degree greater than $2b$, apply \Cref{degree-reduction} with $P=B$.
This preserves the minimum cost of every query on $B$ and hence the minimum solution size of the full instance by \Cref{replace}.
Restart at the root after either change.
If $b\ge1$ and $|R|\le\tau_{1}$, return a small outcome.

For $b\le128$, we can handle every query on $B$ explicitly.
Enumerate all sets $B_{0}\subseteq B$ and all partitions of $B\del B_{0}$.
For each choice, find a minimum solution to the query by testing all subsets of $R\del B_{0}$ of size at most $b$, since deleting $B\del B_{0}$ suffices.
The number of queries is bounded by a constant, so this takes polynomial time.
Let $U$ be the union of $B$ and the solutions chosen for these queries.

To see why this suffices, consider any minimum solution $S$ to the full instance.
One of the queries has $B_{0}=S\cap B$ and partitions $B\del B_{0}$ according to connectivity in $G[R]-S$.
The solution chosen for this query has size at most $|S\cap I|$.
By \Cref{replace}, substituting it for $S\cap I$ gives a minimum solution avoiding every vertex of $I\del U$.
If $I\del U$ is nonempty, bypass one such vertex and restart at the root.
Otherwise, $I\subseteq U$ gives a small outcome.

We may now assume that $b>128$ and that the hypotheses of \Cref{region-reduction} hold.
Steps 2--5 implement one application of this lemma, proved in \Cref{local}.

\paragraph{Step 2. Splitting a region into large pieces.}
Our aim is to find a large connected set that contains few vertices of every dominant solution.
To use \Cref{pieces} for this purpose, we need more candidate pieces than the list can contain.
We therefore seek $\ell=256b^{4}$ large components of $G[R]-\bar{B}$ for some set $\bar{B}\supseteq B$.

Starting with $\bar{B}=B$, the procedure in \Cref{splitsec} looks for a separator that splits a component into at least two large components.
Each successful split adds the separator to $\bar{B}$ and increases the number of large components.
To determine how large a separator to allow, we apply \Cref{pieces} with $\alpha=2$ to the current large components.
Every admissible set meets a listed component in at most $b$ vertices and an unlisted one in fewer than $s_{2}$ vertices.
We use these bounds as limits on the separator size.
The set $\bar{B}$ serves only to define the pieces.
Throughout the procedure, admissibility is defined with respect to the original boundary $B$ in the unchanged graph $G[R]$.

If the size threshold for a large component in \Cref{splitsec} is zero, then $|I|=\bigO(b^{13/2})$ and we return a small outcome.
Otherwise, \Cref{split} either finds a vertex of $I$ belonging to no admissible set or produces the desired pieces.
In the former case, every dominant solution avoids the vertex by \Cref{inherit}, so we bypass it and restart at the root.
In the latter case, we obtain pairwise nonadjacent components $D_{1},\ldots,D_{\ell}$ satisfying
\begin{equation*}
  |\bar{B}|\le(\ell+1)b
  \qquad\text{and}\qquad
  |D_{i}|=\Omega\bigl(|I|/b^{13/2}\bigr)\quad\text{for every }i\in[\ell].
\end{equation*}

\paragraph{Step 3. Finding a large piece with few deletions.}
We need a piece with few edges to the rest of the graph as well as few deletions.
The first requirement will bound the size of the cut cover in Step 4, and the second will bound the size of the new boundary in Step 5.

Every edge leaving one of the selected components has its other endpoint in $\bar{B}$.
By the degree bound from Step 1, there are at most $2b|\bar{B}|$ such edges in total.
Hence at least $\ell/2$ of the components have at most $4b|\bar{B}|/\ell\le5b^{2}$ edges to $\bar{B}$.

Apply \Cref{pieces} to these components with $\alpha=1$.
Since the list has fewer than $16b^{4}<\ell/2$ indices, we can choose a piece $D$ whose index is outside the list.
By \Cref{inherit}, the restriction of every dominant solution $S$ to $R$ is admissible.
Thus the same piece $D$ satisfies
\begin{equation*}
  |S\cap D|\le s_{1}-1<8b^{1/4}
  \qquad\text{for every dominant solution }S.
\end{equation*}
This allows us to choose the dominant solution used in the analysis after we have computed the cut cover.

\paragraph{Step 4. Covering small separators.}
Let $P=N_{G}(D)$ and $L=G[D\cup P]$.
Although $D$ contains few vertices of every dominant solution, its boundary $P$ may still be larger than $B$.
We would like to find a large connected subset of $D$ that can be separated from $P$ by deleting only $\bigO(b^{1/4})$ vertices.

Put $c=s_{1}-1$ and $Q=N_{L}[P]$.
By \Cref{cover}, we can compute a set $M=\Cut(L,Q,c)$ containing $Q$ with the following property.
After any prescribed deletions from $Q$, if two subsets of the remaining vertices of $Q$ can be separated at cost at most $c$, then $M$ contains a minimum separator for them in the remaining graph.
We use the closed neighborhood of $P$ because Step 3 bounds the number of deletions in $D$ but gives no such bound on the number of deletions in $P$.
With this choice of $Q$, the separator bound in \Cref{smallsep} depends only on the deletions in $D$.

Every vertex of $Q$ is incident with an edge between $D$ and $P$.
Step 3 therefore gives $|Q|\le10b^{2}$, and \Cref{cover} yields
\begin{equation*}
  |M|\le |Q|+2|Q|^{2}c=\bigO(b^{17/4}).
\end{equation*}
If $L-M$ is empty, then $D\subseteq M$, so the lower bound on $|D|$ from Step 2 gives a small outcome.
Otherwise, choose a largest component $D'$ of $L-M$.
Since $L$ is connected and has maximum degree at most $2b$, removing $M$ leaves at most $1+2b|M|$ components.
Consequently,
\begin{equation*}
  |D|\le |M|+(1+2b|M|)|D'|.
\end{equation*}
Thus a size bound for this one component suffices to bound the size of $D$ and hence that of $I$.

\paragraph{Step 5. Passing to a smaller boundary.}
The cut cover preserves small minimum separators between two sets, whereas a solution may have to separate several parts of $P$ simultaneously.
We therefore cannot conclude that some minimum solution avoids $D'$ merely because $D'$ is disjoint from $M$.
Instead, we show that if a suitably chosen dominant solution meets $D'$, then a small separator between $D'$ and $P$ must exist.

For the analysis, choose a dominant solution $S$ minimizing $|S\cap(D\del M)|$.
Consider the query on $P$ in $L$ with prescribed deletions $P_{0}=S\cap P$ and the partition of $P\del P_{0}$ induced by connectivity in $L-S$.
By \Cref{replace}, $Y=S\cap D$ is a minimum solution to this query, and replacing it by any other minimum solution to the query preserves dominance.
Since $P\subseteq M$, our choice of $S$ also minimizes $|Y\del M|$ among these minimum solutions.
As $|Y|\le c$ by Step 3, \Cref{smallsep} now gives
\begin{equation*}
  S\cap D'\ne\varnothing
  \quad\Longrightarrow\quad
  \lambda_{L}(D',P)\le3|Y|\le3c.
\end{equation*}

The algorithm does not need to know $S$ or the query it induces.
It computes a minimum $(D',P)$-separator $W$ in $L$.
If $|W|>\tau_{2}=3c$, the chosen solution $S$ avoids $D'$.
We can therefore bypass any one vertex of $D'$ by \Cref{bypass} and restart at the root.

Otherwise, put
\begin{equation*}
  I'=\reach_{L-W}(D'\del W),\qquad B'=N_{G}(I').
\end{equation*}
Since $W$ separates $D'$ from $P$, we have $I'\subseteq D$.
All neighbors of $D$ lie in $L$, so $B'\subseteq W$ and $|B'|\le3c<24b^{1/4}$.
The separator may contain vertices of $D'$, but $D'\del W\subseteq I'$ still gives $|D'|\le|I'|+|W|$.

If $I'=\varnothing$, then $|D'|\le3c$ and the bounds in Steps 2 and 4 give a small outcome.
Otherwise, recurse only on the region $R'=I'\uplus B'$.
If the recursive call returns a size bound, we use \Cref{region-reduction} to bound the size of the current region.

\paragraph{Size analysis and running time.}
An outcome returned by the size test satisfies $|I|\le|R|\le\tau_{1}=b^{16}$.
The proof of \Cref{region-reduction} gives
\[
 |I|\le C_{0} b^{12}+C_{0} b^{47/4}|I'|,\qquad b'<24b^{1/4}<b\quad(b>128).
\]
The boundary size strictly decreases since $24^{4}<129^{3}$.
A region with nonempty interior and empty boundary admits a reduction.
For $b\ge1$, we prove by induction that $|I|\le Cb^{16}$ for a sufficiently large constant $C\ge1$.
For sufficiently large $b$,
\[
 C_{0} b^{47/4}(24 b^{1/4})^{16}\le b^{16}/2,
\]
since $47/4+16/4=63/4<16$.
For bounded $b$, strict descent, the fixed size threshold, and the base case give a constant bound.
Choose $C$ to absorb this bound and the additive term.

Starting with $B=T$ gives $\bigO(|T|^{16})$ vertices.
Because $G$ remains simple and $(|V(G)|,|E(G)|)$ decreases lexicographically, only polynomially many restarts are possible.
Each restart follows a single chain of depth at most $|T|+1$.
\end{proof}

\subsection{Using the budget at the top level}\label{budget}

To improve the kernel-size exponent for \edgesfvs{}, use the deletion budget at the root.
Remove components containing no terminal vertex and reduce degrees, restarting after each change until the maximum degree in $G$ is at most $2|T|$.

\begin{proposition}\label{top}
In deterministic polynomial time, we can decide the instance or reduce the graph $G$ to $\bigO(|T|^{3} k^{16})$ vertices and $\bigO(|T|^{4} k^{16})$ edges while preserving the answer and leaving $k$ unchanged.
\end{proposition}
\begin{proof}
If $T=\varnothing$, return YES; if $k=0$, test whether the empty set is a solution.
Henceforth, assume $|T|,k\ge1$.
Compute $M=\Cut(G,T,k)$ of size $\bigO(|T|^{2}k)$ using \Cref{cover}.
For each component $E$ of $G-M$, find a minimum $(E,T)$-separator $J_{E}$ and let $\ell_{E}=|J_{E}|$.
If $\ell_{E}>3k$, bypass any vertex of $E$ and restart.

On a YES-instance, choose a dominant solution $S$ minimizing $|S\del M|$.
By \Cref{replace}, the set $Y=S\del T$ minimizes the number of additional deletions and then $|Y\del M|$ for the full region $R=(V(G)\del T)\uplus T$, prescribed deletions $P_{0}=T\cap S$, and the partition of $T\del S$ induced by $G-S$.
\Cref{smallsep} with $Q=P=T$ gives
\[
 S\cap E\ne\varnothing\quad\Longrightarrow\quad
 \ell_{E}\le3|S\del T|+|S\cap T|\le3k.
\]
Thus the bypass is safe on YES-instances.
It cannot turn a NO-instance into a YES-instance.
After a restart, the argument may use a different minimum solution.

If all $\ell_{E}\le3k$, take $I_{E}=\reach_{G-J_{E}}(E\del J_{E})$, whose external neighborhood has size at most $\ell_{E}$ and which is disjoint from $T$.
Apply \Cref{region} to each region $R_{E}=I_{E}\uplus N_{G}(I_{E})$, restarting upon any change.
The interiors may overlap, but we count only the original disjoint components $E$.
If no change occurs, $|E|\le\ell_{E}+|I_{E}|=\bigO(\ell_{E}^{16})$, as $\ell_{E}\ge1$ after removing components containing no terminal vertex.
Since $N_{G}(E)\subseteq M$ separates $E$ from $T$, charging boundary incidences to edges leaving $M$ gives
\[
 \sum_{E}\ell_{E}\le\sum_{E}|N_{G}(E)|\le 2|T|\,|M|=\bigO(|T|^{3}k).
\]
Therefore
\[
 |V(G)|=|M|+\sum_{E} |E|
 \ \le\ |M|+\bigO\left((3k)^{15}\sum_{E}\ell_{E}\right)
 =\bigO(|T|^{3} k^{16}).
\]
Each restart requires processing only polynomially many regions, and the degree bound at the root implies that there are at most $|T|\,|V(G)|$ non-terminal edges.
\end{proof}

\step{Two uses of the cut cover.}
The top-level bound charges prescribed deletions to the budget.
Within a piece, however, many boundary vertices may already be deleted; covering cuts on $N_{L}[P]$ eliminates this cost in \eqref{eq:component-cut}.
Applying \Cref{region} directly with $|T|=\bigO(k^{3})$ would give exponent $48$.

\section{Selecting Connected Pieces by Rank}\label{heavy}
Fix a region $R=I\uplus B$ with local graph $G[R]$ and $b=|B|\ge1$.
For $\alpha\in\{1,2\}$, let $s_{\alpha}=\lceil8b^{\alpha/4}\rceil$, and call a piece $D\subseteq R\del B$ \emph{heavy} for an admissible set $Z$ if $|Z\cap D|\ge s_{\alpha}$.
\thmstate{pieces}{\piecesstatement}
\begin{proof}[Proof of \Cref{pieces}]
For any admissible set $Z$, Hall's condition holds for matching the vertices of $Z\del B$ to distinct adjacent components of $G[R]-Z$ that meet $B$.
Here we need only the bound $|X|$, rather than $|X|+2$.
The additive slack of two is used in \Cref{splitsec}.

First fix an admissible set $Z$ and consider a set of indices, called a \emph{bucket}, such that exactly one of the corresponding pieces meets $Z$.
The last step removes this isolation assumption.

\step{The auxiliary graph.}
For a bucket $X\subseteq[\ell]$, contract each $D_{j}$, $j\in X$, to a vertex $h_{j}$ in a copy of $G[R]$, discarding loops and duplicate edges.
Bidirect the resulting graph, replacing every edge with two oppositely directed arcs.
For each $h_{j}$, introduce a bundle $Y_{j}$ of $b$ new sink vertices, each having the same in-neighbors as $h_{j}$ and no outgoing arcs.
Pieces outside the bucket are unchanged.
The construction is confined to the auxiliary graph.
Let $r$ be the rank function of the gammoid defined by this auxiliary graph, with sources $B$ and all vertices as ground elements.
The gammoid has rank $b$.

Fix an admissible set $Z$ for which $D_{i}$, $i\in X$, is heavy and the other pieces in $X$ avoid $Z$.

\step{Rank gain for the target piece.}
We construct a set $A$ with $r(A\cup Y_{i})-r(A)\ge s_{\alpha}-1$.
By Hall's theorem, match the vertices of $Z_{0}=Z\del B$ to distinct adjacent components of $G[R]-Z$ that meet $B$.
Route a path through each assigned component from a boundary vertex to its matched vertex.
Retain the suffix starting at the \emph{last} boundary vertex.
The starting vertices form a set $U$ of size $|Z_{0}|$, one per assigned component.
The resulting paths are disjoint and avoid $B\del U$.
Set
\[
 A=(B\del U)\cup(Z_{0}\del D_{i})\cup\{h_{i}\}.
\]

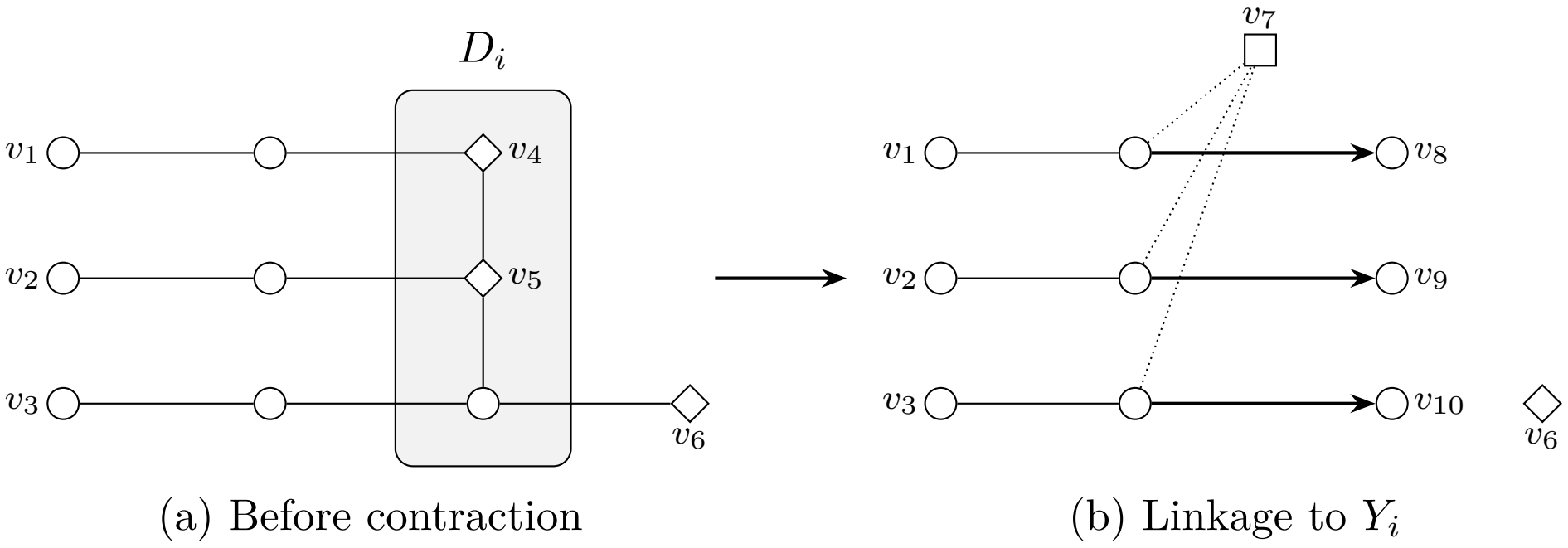
\begin{figure}[!
htbp]
\centering
\begin{tikzpicture}[papergraph]
\filldraw[draw=black,fill=black!5,rounded corners] (2.65,-.5) rectangle (4.05,2.5);
\node at (3.35,2.82) {$D_{i}$};
\foreach \y/\j/\k in {2/1/8,1/2/9,0/3/10}{
\node[v,label={left:$v_{\j}$}] (s\j) at (0,\y) {};
\node[v] (m\j) at (1.65,\y) {};
\draw (s\j)--(m\j);
\node[v,label={left:$v_{\j}$}] (t\j) at (7,\y) {};
\node[v] (n\j) at (8.55,\y) {};
\node[v,label={right:$v_{\k}$}] (y\j) at (10.6,\y) {};
\draw (t\j)--(n\j);
\draw[arr] (n\j)--(y\j);}
\node[cut,label={right:$v_{4}$}](x1)at(3.35,2){};\node[cut,label={right:$v_{5}$}](x2)at(3.35,1){};
\node[v](w)at(3.35,0){};\node[cut,label={below:$v_{6}$}](x3)at(5,0){};
\draw (m1)--(x1)--(x2)--(w)--(x3) (m2)--(x2) (m3)--(w);
\draw[arr] (5.2,1)--(6.25,1);
\node[v,rectangle,label={above:$v_{7}$}](h)at(9.55,2.82){};
\node[cut,label={below:$v_{6}$}] at (11.8,0){};
\foreach \i in {1,2,3}{\draw[densely dotted] (n\i) -- (h);}
\node at (2.45,-.92) {(a) Before contraction};
\node at (9.35,-.92) {(b) Linkage to $Y_{i}$};
\end{tikzpicture}
\caption{First entry into the target piece.
The contracted vertex is $v_{7}=h_{i}$, and $v_{8},v_{9},v_{10}$ are sinks in $Y_{i}$.
All three routes are redirected, including the one that originally ended at $v_{6}$ outside $D_{i}$.
The vertex $v_{6}$ remains in $A$.}\label{routing}
\end{figure}

For each path that meets $D_{i}$, stop it at its first entry into $D_{i}$ and redirect its entering arc to a distinct sink in $Y_{i}$.
This includes paths ending outside $D_{i}$ (\Cref{routing}).
All other paths still end in $Z_{0}\del D_{i}$.
Contracting the pieces $D_{j}$ with $j\in X\del\{i\}$ preserves disjointness, as each such piece lies in one component of $G[R]-Z$ and the path prefixes lie in distinct components.
Shorten the resulting walks to paths and add the trivial paths at $B\del U$.
This gives a linkage of size $b$ to $A\cup Y_{i}$.
The three sets defining $A$ are disjoint, and the contractions leave $Z_{0}\del D_{i}$ unchanged.
Hence
\[
 r(A\cup Y_{i})=b,\qquad |A|=b-|Z\cap D_{i}|+1 ,
\]
and, even when $A$ is dependent,
\[
 r(A\cup Y_{i})-r(A)\ge b-|A|=|Z\cap D_{i}|-1\ge s_{\alpha}-1.
\]

\step{Grouping the other pieces.}
For $j\in X\del\{i\}$, every path from $B$ to $Y_{j}$ avoiding $A$ starts in $U$ and avoids $h_{i}$, $Z_{0}\del D_{i}$, and $Z\cap B\subseteq B\del U$.
Expanding the contracted pieces other than $D_{i}$ and replacing the final arc to a sink with an edge into $D_{j}$ yields a walk in $G[R]-Z$ to $D_{j}$.
Since $D_{j}$ lies in a component of $G[R]-Z$ that contains at most one vertex of $U$, all such paths to the bundle $Y_{j}$, if any exist, have the same starting vertex.
Group the pieces $D_{j}$, $j\in X\del\{i\}$, by this starting vertex, assigning a piece to an arbitrary group if no path from $B$ to its bundle avoids $A$.
For each $u\in B$, let $Q_{u}$ be the union of sinks in its group.

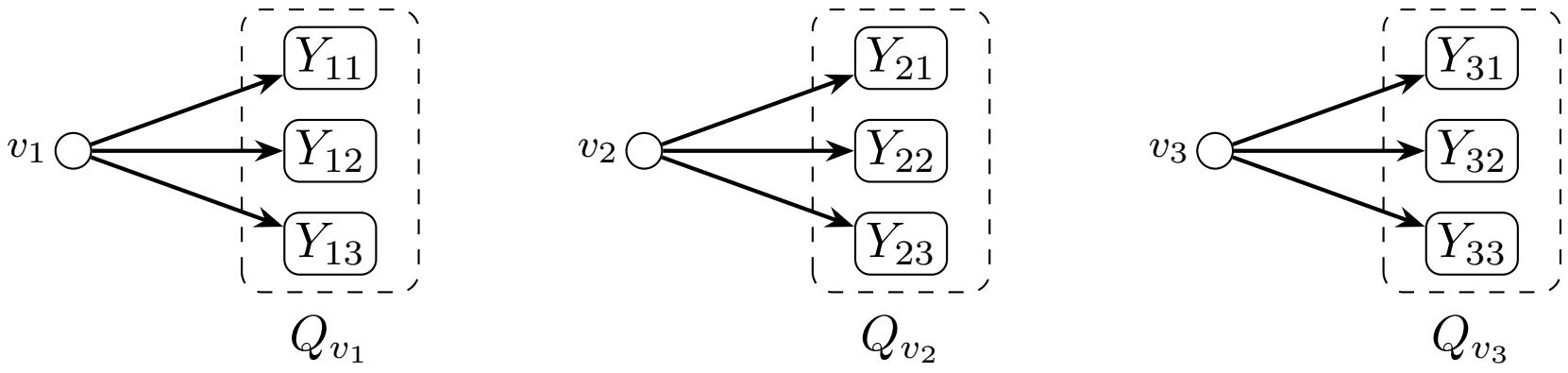
\begin{figure}[!
htbp]
\centering
\begin{tikzpicture}[papergraph]
\foreach \x/\i in {0/1,4/2,8/3}{
\node[v,label={left:$v_{\i}$}](s\i) at (\x,0) {};
\foreach \y/\k in {.65/1,0/2,-.65/3}{
\node[box,inner sep=2pt] (z\i\k) at (\x+1.8,\y) {$Y_{\i\k}$};
\draw[arr] (s\i)--(z\i\k);}
\draw[dashed,rounded corners] (\x+1.18,-.99) rectangle (\x+2.42,.99);
\node at (\x+1.8,-1.32) {$Q_{v_{\i}}$};}
\end{tikzpicture}
\caption{Grouping after blocking $A$.
The arrows indicate reachability.
Every path to the sinks in one box meets $A$ or its source, so the rank gain of the group is at most one.}\label{group}
\end{figure}

As illustrated in \Cref{group}, every path from $B$ to $A\cup Q_{u}$ meets $A\cup\{u\}$.
Truncating each path of a linkage at its first visit to this separator preserves disjointness, so
\begin{equation}\label{eq:group-rank}
 r(A\cup Q_{u})\le r(A\cup\{u\})\le r(A)+1 .
\end{equation}
We have at most $b$ groups, each with a rank gain of at most one.
The matching, the set $A$, and the groups are used only in the analysis.

\step{A deterministic test in one bucket.}
Given the digraph, sources, and ground set defining a gammoid, and a rational $\gamma>0$, the algorithm of \cite[Corollary 1.4]{KK} computes a finite field, a positive integer scale $\tau$, and explicit subspaces for the ground elements in deterministic time polynomial in the input size and $1/\gamma$.
Write $\mathcal V(D)$ for the sum of the subspaces associated with the elements of $D$.
The subspaces satisfy the following inequality simultaneously for every set $D$:
\[
 \left|\dim\mathcal V(D)/\tau-r(D)\right|\le\gamma .
\]
Set $\gamma=1/100$ and use the same representation throughout the bucket, restricting the ambient space to the full span of dimension at most $(b+\gamma)\tau$.
The fourth tensor power $V^{\otimes4}$ of a subspace $V$ is spanned by tensor products of four basis vectors, allowing repetitions, and has dimension $(\dim V)^{4}$.

Process the indices in $X$ in any fixed order, retaining $j$ if adding $\mathcal V(Y_{j})^{\otimes4}$ to the sum of the retained tensor spaces increases its dimension by at least $8b^{\alpha}\tau^{4}$.
The number of retained indices is at most
\[
 \frac{(b+\gamma)^{4}}{8b^{\alpha}}<b^{4-\alpha}.
\]
Since the tensor exponent is fixed, explicit bases and Gaussian elimination suffice for polynomial running time.

For the analysis, let $\pi$ denote projection modulo $\mathcal V(A)$.
For every set $W$, even if $A\cup W$ is dependent,
\[
 \dim\pi\mathcal V(W)=\dim\mathcal V(A\cup W)-\dim\mathcal V(A),\quad
 \left|\frac{\dim\pi\mathcal V(W)}{\tau}-(r(A\cup W)-r(A))\right|\le2\gamma .
\]
Under $\Pi=\pi^{\otimes4}$, the tensor space $\mathcal V(W)^{\otimes4}$ maps onto $(\pi\mathcal V(W))^{\otimes4}$.
The image corresponding to $i$ therefore has dimension at least $(s_{\alpha}-1-2\gamma)^{4}\tau^{4}$.
The images for all other indices lie in
\[
 \sum_{u\in B}(\pi\mathcal V(Q_{u}))^{\otimes4},
 \qquad\text{of dimension at most }b(1+2\gamma)^{4}\tau^{4}
\]
by \eqref{eq:group-rank} and the fact that each bundle lies in its group.

Let $K$ be the sum of previously retained spaces and $T_{i}=\mathcal V(Y_{i})^{\otimes4}$.
The surjection $(K+T_{i})/K\to(\Pi K+\Pi T_{i})/\Pi K$ implies
\[
 \dim(K+T_{i})-\dim K
 \ge\dim(\Pi K+\Pi T_{i})-\dim\Pi K
 \ge\dim\Pi T_{i}-\dim\Pi K .
\]
By the preceding bounds, the increment is at least
\[
 \left((8b^{\alpha/4}-1.02)^{4}-b(1.02)^{4}\right)\tau^{4}
 \ \ge\ (6.98^{4}-1.02^{4})b^{\alpha}\tau^{4}>8b^{\alpha}\tau^{4} .
\]
Thus the test retains $i$ regardless of the processing order, without knowing $A$ or $Z$.

\step{Isolation without knowing $Z$.}
Let $p$ be the least power of two at least $4b$.
Use a binary field of order the least power of two at least $\max(\ell,p)$, with distinct elements for the indices.
Enumerate all affine maps, including constants, and project their outputs onto $\log_{2}p$ coordinates to define the buckets.
The trials are indexed by ordered pairs of affine coefficients, including repetitions of the projected maps.
The outputs of two distinct inputs under a uniform random affine map are independent and uniform before projection: each pair of outputs determines one map.
The collision frequency after projection is therefore $1/p$.
Constructing the field by testing monic polynomials of logarithmic degree and enumerating the $\bigO((\ell+b)^{2})$ trials take polynomial time.

Run the test in every nonempty bucket of every trial.
For any fixed admissible $Z$ and heavy piece $D_{i}$, at most $b-1$ other pieces meet $Z$.
By the union bound, the fraction of trials placing one of these other pieces in the bucket of $i$ is at most $(b-1)/p<1/4$.
In all remaining trials $i$ is retained.
Since the argument applies to each $(Z,i)$ separately, the fixed list $\mathcal I$ of indices retained in at least half the trials contains the index of every heavy piece for every admissible set.
Each trial retains fewer than $pb^{4-\alpha}$ indices.
Double-counting the retained indices over all trials gives $|\mathcal I|<2pb^{4-\alpha}<16b^{5-\alpha}$.
\end{proof}

\section{From a Region to a Smaller Boundary}\label{local}
This section proves \Cref{region-reduction}.
\thmstate[Region reduction]{region-reduction}{\regionreductionstatement}
We next use the rank test to split a region, bypass a vertex, or certify a size bound (a \emph{small outcome}).
If the region can be split, we select a large piece and use a small separator to pass to a new region.

\subsection{Splitting a region}\label{splitsec}
The splitting routine uses $\alpha=2$ to bound separator costs.
Once sufficiently many pieces have been obtained, we use $\alpha=1$ in \Cref{step} to obtain a stronger bound for one piece.
Both stages use the same graph and source set.

Fix a region $R=I\uplus B$ with local graph $G[R]$ and $b=|B|>128$.
Suppose the maximum degree of $G[R]$ is at most $2b$ and every component meets $B$.
Let $\ell=256b^{4}$ be the desired number of large components, $K=(\ell+1)b$, and $h=s_{2}=\lceil8\sqrt b\rceil$.
Set
\[
 L(d)=16b(2bd+1),\qquad
 a=\left\lfloor\frac{|I|}{K(2b+1)+16b^{3}L(b)+\ell L(h)}\right\rfloor.
\]
If $a=0$, then $|I|=\bigO(b^{13/2})$.
Otherwise $a=\Omega(|I|/b^{13/2})$, since the denominator is $\bigO(b^{13/2})$ and $\lfloor x\rfloor\ge x/2$ for $x\ge1$.

For $B\subseteq \bar{B}\subseteq R$, call a component of $G[R]-\bar{B}$ \emph{large} if it has at least $a$ vertices.

\begin{lemma}\label{split}
For $a\ge1$, we can find in deterministic polynomial time either a vertex of $I$ that belongs to no admissible set or $\ell$ components of $G[R]-\bar{B}$ each with at least $a$ vertices for some set $B\subseteq \bar{B}$ with $|\bar{B}|\le K$.
\end{lemma}

\begin{proof}
Start with $\bar{B}=B$.
Each call to \Cref{pieces} uses the unchanged graph $G[R]$ and boundary $B$.
The varying set $\bar{B}$ specifies only the pieces, which are disjoint, pairwise nonadjacent connected subsets of $R\del B$.
In particular, the rank test retains $\bar{B}$ in $G[R]$, and an admissible set $Z$ may intersect $\bar{B}$.

While there are fewer than $\ell$ large components, apply \Cref{pieces} with threshold $h$ to all large components.
Assign the bound $d=b$ to each of the fewer than $16b^{3}$ listed components and $d=h$ to each unlisted one.
For a large component with assigned bound $d$, every admissible set $Z$ meets it in at most $d$ vertices.

Each successful split below increases the number of large components and adds at most $b$ vertices to $\bar{B}$ (as $h\le b$).
Thus, after $j$ successful splits, $|\bar{B}|\le(j+1)b\le K$.
Some large component $C$ satisfies $|C|\ge L(d)a$.
Otherwise, since every component has a neighbor in $\bar{B}$ and there are at most $2b|\bar{B}|$ components, counting $\bar{B}$, the small components, and both classes of large components gives
\[
 |I|< [K(2b+1)+16b^{3}L(b)+\ell L(h)]a\le |I|.
\]

Root a spanning tree of $C$.
Repeatedly remove the subtree of a deepest vertex whose current subtree has at least $a$ vertices.
This yields disjoint connected sets, called \emph{chunks}, of sizes between $a$ and $1+2b(a-1)\le 2ba$, leaving fewer than $a$ vertices.
By the lower bound on $|C|$, there are more than $d$ chunks.
Test each pair for a separator of size at most $d$ in $G[C]$ avoiding both chunks, using vertex splitting with capacity one outside the chunks and $d+1$ on their vertices and the edge arcs.
Upon a successful test, add the separator to $\bar{B}$ and recompute the large components and their list.
The two chunks lie in distinct new large components, increasing the count by at least one.
Hence at most $\ell$ splits are performed.

\step{When no pair admits such a separator.}
Every admissible $Z$ meets at most $d$ chunks.
At least one chunk is disjoint from $Z$, and all such chunks belong to one component $J$ of $G[R]-Z$, since otherwise $Z\cap C$ separates two of these chunks in $G[C]$ at cost at most $d$.
This holds even if $Z$ meets $\bar{B}$.
Hence $|C\del J|\le e=(2bd+1)a$ and $|C|\ge16be$.
Bidirect $G[R]$, add a sink copy $v'$ of each $v\in C$ with the same incoming arcs, and use sources $B$.
In a uniform layer of rank $e+1$, take distinct elements $\widehat v$ for $v\in C$.
Select representative pairs $(v',\widehat v)$ using \Cref{representative-families}.
Each pair is independent since every component meets $B$ and $C$ avoids $B$.
At most $2b(e+1)\le4be<|C|$ pairs are selected.

Fix any admissible $Z$ and $x\in Z\cap C$.
Match the vertices of $Z\del B$, together with a duplicate of $x$, to distinct adjacent components of $G[R]-Z$ that meet the boundary, excluding $J$.
Indeed, if a subset of requests corresponds to $X\subseteq Z\del B$, its size is at most $|X|+1$ and its neighborhood still has size at least $|X|+2-1$.
The two units of slack in admissibility therefore suffice for Hall's condition.

Route each request from a boundary vertex in its assigned component, directing the duplicate to $x'$.
These paths have distinct endpoints and disjoint prefixes in their assigned components.
Add trivial paths at the vertices of $Z\cap B$ and $B\cap J$, which the assigned components avoid.
Thus the pair corresponding to $x$ extends the witness
\[
 \big(Z\cup(B\cap J),\ \{\widehat v:v\in(C\del J)\del\{x\}\}\big).
\]
The uniform witness contains at most $e-1$ elements.
No other pair extends the witness: those for $v\in(C\del J)\del\{x\}$ are blocked in the uniform layer.
For $v\in C\cap J$, a path to $v'$ in an extending linkage must avoid the witness $Z\cup(B\cap J)$.
Its last original vertex is adjacent to $v$ and outside $Z$, so its entire prefix in the original graph lies in $J$.
It must start in $B\cap J$, which is impossible, even when $J$ has no boundary vertex.
Thus the pair for $x$ must be selected.

The selection depends only on $G[R],B,C,e$ and works for every admissible $Z$.
Any vertex of $C$ whose pair is not selected belongs to no admissible set.
\end{proof}

\subsection{Covering small cuts after prescribed deletions}\label{coversec}

We now construct a cut cover after prescribed vertex deletions.
We refine the gammoid-based approach~\cite{KW,KK,ESW} by bounding the rank of the uniform layer in terms of the number of additional deletions.

\begin{lemma}\label{cover}Given a graph $L$, a set $Q\subseteq V(L)$ of $q$ vertices and an integer $c\ge 0$, we can compute a cut-covering set $M=\Cut(L,Q,c)$ deterministically in polynomial time, with
\[
 Q\subseteq M,\qquad |M|\le q+2q^{2} c.
\]
For every $U\subseteq Q$ and $A,B\subseteq Q\del U$, whenever the minimum $(A,B)$-separator in $L-U$ has size at most $c$, one such separator lies in $M\del U$.
Separator endpoints may be deleted.
\end{lemma}

\begin{proof}
Return $Q$ if $c=0$, $q=0$ or $V(L)=Q$.
Fix $U\subseteq Q$ and $A,B\subseteq Q\del U$ such that a minimum $(A,B)$-separator in $L-U$ has size at most $c$.
Because paths of length zero at vertices of $U$ must be hit, the minimum separators between $A^{+}=A\cup U$ and $B^{+}=B\cup U$ in $L$ are precisely the unions of $U$ with minimum $(A,B)$-separators in $L-U$.
The two sides need not be disjoint.
Fix such a minimum separator $S$, so $|S\del Q|\le c$.

Bidirect $L$, add private sources $w^{*}\to w$ for $w\in Q$ and sink copies $x'$ of the incoming arcs of each $x\notin Q$.
Use two copies of the gammoid with these sources and a uniform layer of rank $\min(c,|V(L)\del Q|)$ with distinct elements $\widehat x$, $x\notin Q$.
Select a representative family of independent triples $(x',x',\widehat x)$ using \Cref{representative-families}, with one entry in each layer.

Suppose $v\notin Q$ belongs to every minimum separator for the enlarged sides.
Consider the witnesses
\[
 S\cup\{w^{*}:w\in Q\del A^{+}\},\qquad
 S\cup\{w^{*}:w\in Q\del B^{+}\},\qquad
 \{\widehat x:x\in(S\del Q)\del\{v\}\}.
\]
We show that the triple corresponding to $v$ extends these witnesses.
By Menger's theorem, $|S|$ disjoint $A^{+}$--$B^{+}$ paths give $|S|$ disjoint $A^{+}$--$S$ paths.
If there is no linkage from $A^{+}$ to $S\cup\{v'\}$, there exists a separator $C$ of size $|S|$ consisting of original vertices, since separating $S$ alone requires that many.
This $C$ separates $A^{+}$ from $B^{+}$, since every such path meets $S$, and therefore contains $v$.
As $C$ is also a minimum $A^{+}$--$S$ separator, some $A^{+}$--$S$ path meets $C$ solely in $v$.
Redirect its entering arc at $v$ to $v'$ (possible since $v\notin A^{+}$), contradicting separation by $C$.
Prepend the private source arcs and add trivial paths at the unused private sources to obtain the first required linkage.
The argument for the other side is symmetric.

A different candidate $x\in S\del Q$ is blocked by the uniform witness.
If $x\notin Q\cup S$ extends both gammoid witnesses, the paths ending at $x'$ give connections from both sides to $x$ avoiding $S$, a contradiction.
Thus the triple corresponding to $v$ is selected.

The selection is independent of $U,A,B$.
For every such choice of $U,A,B$, each unselected vertex outside $Q$ is avoided by some minimum separator.
In a temporary copy of the graph, repeatedly bypass one such vertex and recompute the selection until at most $q+2q^{2}c$ vertices remain.
Each bypass preserves connectivity under deletions avoiding that vertex, so the minimum separator size for every such choice of $U,A,B$ is preserved.
Return the remaining vertex set; minimum separators in this temporary graph lift unchanged to the original graph.
\end{proof}

\subsection{Separating a component from the boundary}

We adapt the separator argument of \cite[Lemmas 5.1--5.2]{ESW} to two choices of the cut-covering set.
Let $L$ have boundary $P$, and fix $P_{0}\subseteq P$ and a partition of $P\del P_{0}$.
For $Q=P$ or $Q=N_{L}[P]$, let $M=\Cut(L,Q,c)$.
Let $Y\subseteq V(L)\del P_{0}$ have minimum size such that its deletion in $L-P_{0}$ separates vertices in different parts.
Among such sets, choose $Y$ minimizing $|Y\del M|$, and assume $Y\cap P=\varnothing$ and $|Y|\le c$.
Recall that $\lambda_{L}(E,P)$ is the minimum $(E,P)$-separator size, allowing endpoints.

\begin{lemma}\label{smallsep}For any component $E$ of $L-M$ meeting $Y$,
\[
 \lambda_{L}(E,P)\le
 \begin{cases}
  3|Y|+|P_{0}| &\text{if }Q=P,\\
  3|Y| &\text{if }Q=N_{L}[P].
 \end{cases}
\]
\end{lemma}
At the top level, we can charge the size of $P_{0}$ to the global budget.
In recursive calls, we need the second bound because $|P_{0}|$ may exceed $|Y|$.

\begin{proof}
Fix $v\in E\cap Y$.
Put $Z=Y\del Q$, $U=P_{0}\cup(Y\cap Q)$, $J=L-U$ and $Q^{*}=Q\del U$.
For the components $V_{i}$ of $J-Z$, write $Q_{i}=V_{i}\cap Q^{*}$.
Use the nonempty sets $Q_{i}$ as parts, but retain all components in the graph.
For an index set $I$, let $Q_{I}=\bigcup_{i\in I}Q_{i}$.
Since $Z$ separates $Q_{I}$ from $Q^{*}\del Q_{I}$ in $J$ and $|Z|\le c$, \Cref{cover} guarantees a minimum separator for these two sides contained in $M\del U$.
Call such a separator \emph{covered}.

Every covered separator $S$ for a single part $Q_{i}$ separates $v$ from $Q_{i}$.
Otherwise let $W=\reach_{J-S}(Q_{i}\del S)$ and $Z_{W}=Z\cap W$, which contains $v$.
The set
\[
 (S\cap(V_{i}\cup Z))\cup Z_{W}
\]
separates $Q_{i}$ from the other parts: any path avoiding it would, upon first leaving $V_{i}$, enter $Z$ along a prefix that avoids $S$, and hence would enter $Z_{W}$.
Hence $|S\del(V_{i}\cup Z)|\le|Z_{W}|$.
Replace $Z_{W}$ in $Y$ by $S\del(V_{i}\cup Z)$.
Since $N_{J}(V_{i})\subseteq Z$ and $N_{J}(W)\subseteq S$, this replacement isolates $V_{i}\cup W$ from the vertices outside it that are not deleted.
Moreover, $W\cap Q^{*}\subseteq Q_{i}$, so the vertices of $P$ inside this union that are not deleted lie in one old component and hence one part of the prescribed partition.
Every component containing no restored vertex lies within an old component.
The number of additional deletions does not increase, yet fewer deleted vertices lie outside $M$, since $v\notin M$ is restored and the new deletions lie in $S\subseteq M$.
This contradicts the choice of $Y$.

If $v$ cannot reach $Q^{*}$ in $J$, put $C=\varnothing$.
Otherwise choose an inclusion-minimal $I$ with a covered separator $S_{I}$ leaving $v$ connected to $Q_{I}$.
Such a set exists because the empty separator works for the full index set, and the single-part argument gives $|I|\ge2$.
Split $I$ into two nonempty parts.
By minimality, a covered separator for either part separates $v$ from that part of $Q_{I}$, while $S_{I}$ separates $v$ from the complement.
Their union $C\subseteq M\del U$ separates $v$ from $Q^{*}$ in $J$ and has size at most $3|Z|$.

For $Q=P$, add $P_{0}$ to $C$.
For $Q=N_{L}[P]$, add only $Y\cap Q$ instead.
Any path from $v$ to $P$ first enters $Q$ at a vertex outside $P$.
This vertex either belongs to $Y\cap Q$ or lies in $Q^{*}$ and is reached by a prefix in $J$.
Thus no such path avoids $C\cup(Y\cap Q)$.
The latter separator has size at most $3|Z|+|Y\cap Q|\le3|Y|$.
Both separators lie in $M$, so separating $v$ from $P$ also separates its entire component $E$ of $L-M$.
\end{proof}

\step{Tightness of the factor three.}
Consider three arms $p_{i}q_{i}x_{i}v$, $i=1,2,3$, sharing only $v$.
Let $P=\{p_{1},p_{2},p_{3}\}$ have singleton parts and $P_{0}=\varnothing$.
Then $Y=\{v\}$ is the unique set of minimum size separating the three parts.
With $c=1$, both choices of $Q$ admit $M=Q$ as a cut cover.
Indeed, consider any choice of prescribed deletions for which a minimum separator of size one lies outside $Q$.
It separates the two sides within the component of $v$.
No arm in this component meets both sides, since it would contain a path between them entirely in $Q$.
Thus one side meets only one arm in this component, and deleting its $q_{i}$ (or $p_{i}$ for $Q=P$) suffices.
The component $E$ containing $v$ in $L-M$ has $\lambda_{L}(E,P)=3=3|Y|$, certified by three disjoint paths $x_{i}q_{i}p_{i}$ and the separator $P$.
The coefficient three is therefore tight under the cut-cover guarantee alone.

\subsection{Proof of the region reduction lemma}\label{step}

We now prove \Cref{region-reduction} by analyzing Steps 2--5 of the recursive reduction in \Cref{common}.
We show that these steps either identify a vertex that can be safely bypassed, certify a size bound, or produce a region with a smaller boundary satisfying the required size estimate.

Suppose \Cref{split} finds $\ell$ large components $D_{1},\ldots,D_{\ell}$ of $G[R]-\bar{B}$.
All their external neighbors in $G$ lie in $\bar{B}$, since $B\subseteq \bar{B}$.
At most $2bK$ edges join them to $\bar{B}$, so at least half have at most $4bK/\ell\le5b^{2}$ such edges.
Put $s=s_{1}=\lceil8b^{1/4}\rceil$ and $\tau_{2}=3(s-1)=\bigO(b^{1/4})$.
Since $\ell/2>16b^{4}$, Step 3 can select such a piece $D$ outside the list returned by \Cref{pieces} with $\alpha=1$, using the same $G[R],B$ as in \Cref{splitsec}.
By \Cref{inherit}, the restriction of any dominant solution $S$ to $G[R]$ is admissible, even if $S$ meets $\bar{B}$.
Thus the same piece $D$ satisfies
\begin{equation}\label{eq:light-piece}
 |S\cap D|\le s-1<8b^{1/4}
\end{equation}
for all dominant solutions $S$.

\step{The cut cover and local optimality.}
As in Step 4, let $P=N_{G}(D)$, $L=G[D\cup P]$, $Q=N_{L}[P]$ and $M=\Cut(L,Q,s-1)$.
At most $5b^{2}$ vertices on each side are incident with edges between $D$ and $P$.
Thus $|Q|\le10b^{2}$ and $|M|=\bigO(b^{17/4})$.
The connectivity of $D$ and the degree bound imply that $L-M$ has at most $1+2b|M|=\bigO(b^{21/4})$ components.

For the analysis, fix a dominant solution $S$ to the full instance minimizing $|S\cap(D\del M)|$, and put $P_{0}=S\cap P$.
Partition $P\del P_{0}$ according to connectivity in $L-S$.
By \Cref{replace}, $Y=S\cap D$ has minimum size among sets $Y'\subseteq V(L)\del P_{0}$ whose deletion in $L-P_{0}$ separates different parts, and subject to this minimizes $|Y\del M|$.
Indeed, for any such set $Y'$ of minimum size (possibly including additional boundary vertices), $S'=(S\del D)\cup Y'$ is a solution of size $|S|$ by \Cref{replace}.
It retains all deleted terminal vertices and, since $S$ maximizes the number of deleted terminal vertices, is also dominant.
Since $P\subseteq M$,
\[
 |Y'\del M|=|S'\cap(D\del M)|\ge |S\cap(D\del M)|=|Y\del M|.
\]
By \Cref{smallsep} and \eqref{eq:light-piece}, for each component $D'$ of $L-M$,
\begin{equation}\label{eq:component-cut}
 S\cap D'\ne\varnothing\quad\Longrightarrow\quad
 \lambda_{L}(D',P)\le\tau_{2}.
\end{equation}
While \eqref{eq:light-piece} holds for all dominant solutions, \eqref{eq:component-cut} holds for the particular solution chosen after computing $D,M$.
Neither this solution nor the boundary partition used in the analysis is needed by the algorithm.

\step{The separator and the new region.}
If $L-M$ is empty, the size estimate below gives the second outcome.
Otherwise, let $D'$ be the largest component selected in Step 4 and $W$ the minimum $(D',N_{G}(D))$-separator computed in Step 5.
If $|W|>\tau_{2}$, then $S$ avoids $D'$ by \eqref{eq:component-cut}.
Thus any vertex of $D'$ can be safely bypassed, giving the first outcome.
Otherwise put
\[
 I'=\reach_{L-W}(D'\del W),\qquad B'=N_{G}(I').
\]
We have $I'\cap P=\varnothing$, and $D$ has no neighbor outside $L$.
Thus $I'\subseteq D$, $B'\subseteq W$, and $|D'|\le|I'|+|W|$, so $b'=|B'|\le\tau_{2}<24b^{1/4}$.
If $I'=\varnothing$, then $|D'|\le|W|$ and the size estimate below gives the second outcome.
If $I'\ne\varnothing$, return the region $R'=I'\uplus B'$ in the unchanged graph.

\begin{figure}[!
htbp]
\centering
\begin{tikzpicture}[papergraph]
\draw[rounded corners,thick] (0,-1.45) rectangle (11.8,1.45);
\node at (11.38,1.1) {$L$};
\filldraw[rounded corners,fill=black!6,draw=black] (5.15,-1.15) rectangle (11.05,1.15);
\node at (6.35, .945) {$I'$};
\draw[fill=white,rounded corners] (7.25,-.7) rectangle (10.45,.7);
\node at (8.85,0) {$D'$};
\foreach \y in {-.85,0,.85}{
\draw (1,\y)--(2.5,\y)--(4,\y)--(5.15,\y)--(7.25,\y*.6);
\node[v] at (1,\y) {};
\node[v] at (2.5,\y) {};
\node[v] at (4,\y) {};
\node[v,rectangle] at (5.15,\y) {};
}
\node at (1,1.82) {$P$};\node at (2.5,1.82) {$N_{L}(P)$};\node at (5.15,1.82) {$W$};
\draw[thick] (.55,-1.65)--(.55,-1.83)--(3,-1.83)--(3,-1.65);
\node at (1.78,-2.12) {$Q\subseteq M$};
\end{tikzpicture}
\caption{A recursive step when $W$ avoids $D'$.
The shaded interior $I'$ reachable from $D'$ in $L-W$ has external neighborhood contained in $W$.}\label{descent}
\end{figure}
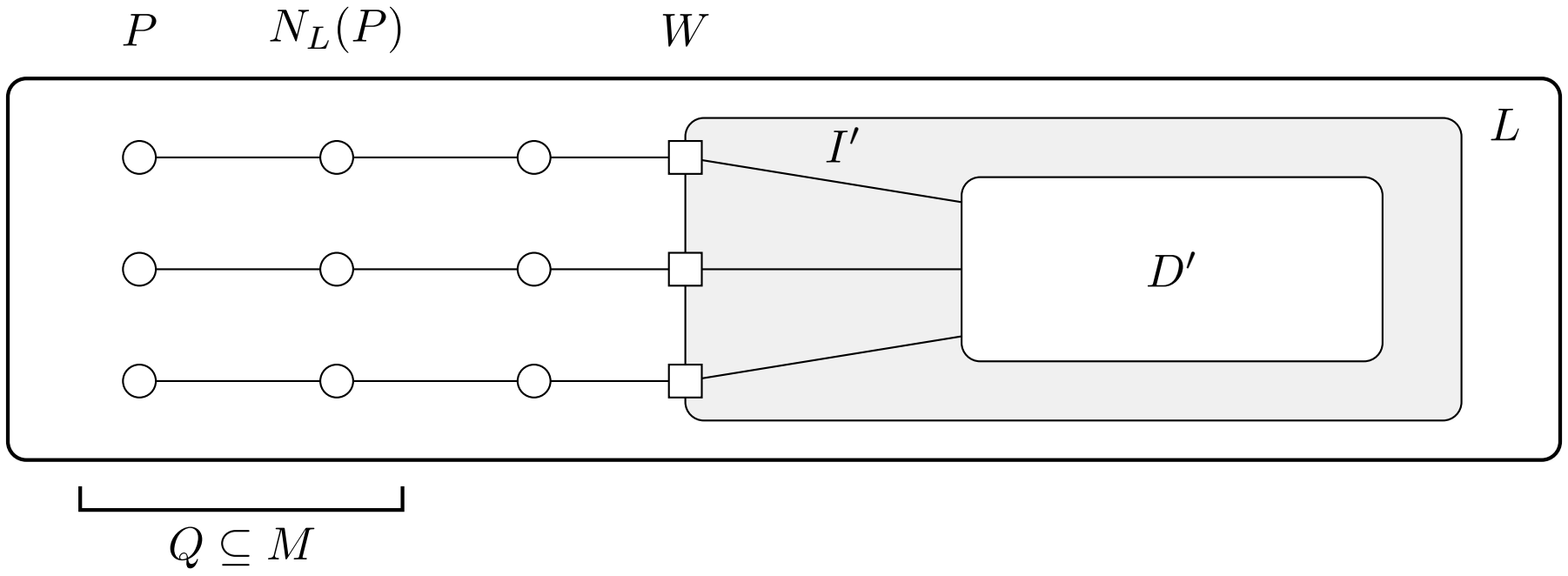

\Cref{descent} illustrates the construction when $W$ avoids $D'$.

\begin{proof}[Proof of \Cref{region-reduction}]
Steps 2--5 stop at a bypass, a size bound, or the construction of a region $R'=I'\uplus B'$ with $I'\ne\varnothing$.
If a vertex is returned by \Cref{split}, then \Cref{inherit,bypass} gives the first outcome.
The large-separator case in \Cref{step} also gives the first outcome.
In the stopping cases, interpret $I'=B'=\varnothing$ in the size estimate.

\begin{table}[!
htbp]\centering\small
\begin{tabular}{@{}lll@{}}\toprule
Quantity & Upper bound & Reason\\\midrule
$|I|/|D|$ & $\bigO(b^{13/2})$ & Minimum piece size in \Cref{split}\\
$|N_{L}[P]|$ & $\bigO(b^{2})$ & Incidences with $\bar{B}$\\
$|M|$ & $\bigO(b^{17/4})$ & $q+2q^{2}c$ with $c=\bigO(b^{1/4})$\\
Components of $L-M$ & $\bigO(b^{21/4})$ & Maximum degree $2b$\\
Coefficient of $|I'|$ & $\bigO(b^{47/4})$ & $13/2+21/4=47/4$\\\bottomrule
\end{tabular}
\caption{Size estimates in one descent.
The last row accounts for the multiplicative factor incurred by recursing on a single component.}\label{factors}
\end{table}

Consider an application of these steps in which no bypass is found.
If $a>0$, the lower bound $|D|\ge a$ and the component count in \Cref{factors} give
\[
 |I|=\bigO(b^{13/2}|D|)=\bigO\big(b^{43/4}+b^{47/4}|D'|\big),
\]
where $|D'|=0$ if $L-M$ is empty.
In the small-separator case, $|D'|\le |I'|+24b^{1/4}$.
We also cover the stopping cases $a=0$ and $L-M$ empty by setting $|I'|=0$, obtaining
\[
 |I|\le C_{0} b^{12}+C_{0} b^{47/4}|I'|,\qquad b'<24b^{1/4}<b\quad(b>128).
\]
If $I'=\varnothing$, adding $b$ gives $|R|=\bigO(b^{12})$.
Otherwise, $R'=I'\uplus B'$ is a region in the unchanged graph, and adding $b$ and using $|I'|\le|R'|$ gives the stated bound.
\end{proof}

\section{Applications}\label{applications}
Gallai's $A$-path theorem~\cite{Gallai,Schrijver,HK} underlies both applications.
An $A$-path has distinct endpoints in $A$ and no internal vertex in $A$.
We can find in polynomial time either $k+1$ vertex-disjoint $A$-paths or a set of at most $2k$ vertices meeting all $A$-paths.

\subsection{Vertex Multiway Cut with Deletable Terminal Vertices}

Discard components with at most one terminal vertex.
Apply Gallai's theorem~\cite[Theorem 1]{HK} with $A=T$.
The $k+1$ disjoint paths certify a NO-instance.
Otherwise, the hitting set $S$ of size at most $2k$ is a solution, since every path between two terminal vertices contains a $T$-path.

Construct a bipartite graph recording adjacency between $S$ and the terminal components of $G-S$.
Each such component has a neighbor in $S$.
If there are more than $2|S|$ terminal components, compute a maximum matching after duplicating each vertex of $S$.
Starting from the unmatched components, follow alternating paths along nonmatching edges to the copies and matching edges back.
Let $\mathcal R$ be the reached components and $U$ their neighborhood in $S$.
Both copies of every $u\in U$ are reached, since any matching edge from a reached component has already been traversed.
Because the matching is maximum, every reached copy is matched, and its mate lies in $\mathcal R$.
Thus $U\ne\varnothing$, and the two copies of each $u\in U$ are matched to two distinct components in $\mathcal R$, with no component assigned twice.
We call this a two-fold expansion.

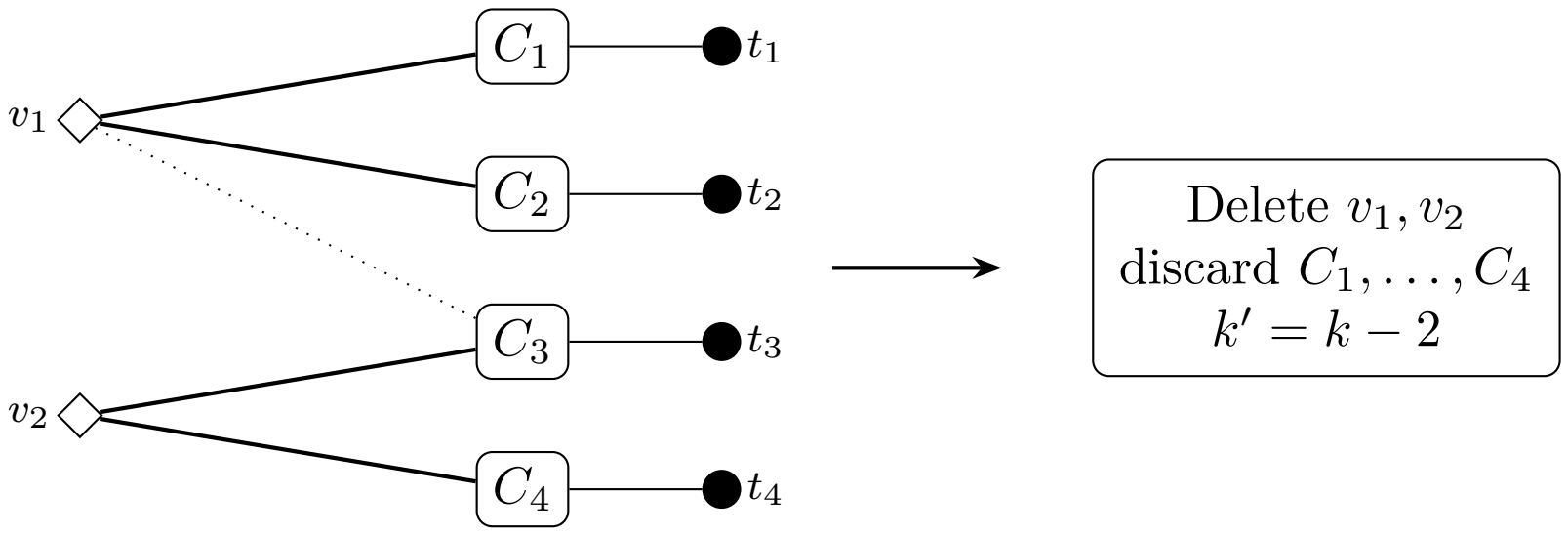
\begin{figure}[!
htbp]
\centering
\begin{tikzpicture}[papergraph]
\foreach \i/\y in {1/1.5,2/.5,3/-.5,4/-1.5}{
\node[box,inner sep=3pt] (c\i) at (4,\y) {$C_{\i}$};
\node[term,label={right:$t_{\i}$}] (t\i) at (5.35,\y) {};
\draw (c\i)--(t\i);}
\node[cut,label={left:$v_{1}$}](u)at (1,1){};\node[cut,label={left:$v_{2}$}](w)at (1,-1){};
\draw[thick] (c1)--(u)--(c2) (c3)--(w)--(c4);
\draw[dotted] (u)--(c3);
\draw[arr](6.1,0)--(7.25,0);
\node[box] at (9.45,0) {Delete $v_{1},v_{2}$\\discard $C_{1},\ldots,C_{4}$\\$k'=k-2$};
\end{tikzpicture}
\caption{Two-fold expansion.
Only the assigned components are shown.
The solid incidences specify two vertex-disjoint paths between terminal vertices, and the dotted incidence is an additional edge.
The components have no external neighbors outside $\{v_{1},v_{2}\}$.}\label{twice}
\end{figure}

\begin{ruleenv}[Two-fold expansion]
For the sets $U,\mathcal R$ from the two-fold expansion, reject if $|U|>k$.
Otherwise remove $U$ and all components in $\mathcal R$ and decrease $k$ by $|U|$.
\end{ruleenv}
\begin{proof} For each $u$, a path between terminal vertices through $u$ links its two assigned components (\Cref{twice}).
These disjoint paths require at least $|U|$ deletions among the removed vertices, so restricting a solution of size at most $k$ leaves a solution of size at most $k-|U|$.
Conversely, adding $U$ to a solution of the remaining graph is safe because each restored component is isolated and contains one terminal vertex.
\end{proof}
Repeat from the initial component-discarding step after each application.
Each application removes vertices, so the process terminates in polynomial time.
At termination, at most $3|S|\le6k_{0}$ terminal vertices remain, including those in $S$, where $k_{0}$ is the input budget.
\Cref{region} and the degree bound give $\bigO(k_{0}^{16})$ vertices and $\bigO(k_{0}^{17})$ edges.

\subsection{Subset Feedback Vertex Set with Deletable Terminal Vertices}

Our preprocessing adapts the forest-based counting argument of Hols and Kratsch~\cite[Section 4]{HK}.
To improve the bound on the number of terminal edges, we use a separate small path-hitting set for each exit of a leaf in the auxiliary forest.

\begin{proposition}\label{marks}
Given a D-SFVS instance with budget $k$, a deterministic polynomial-time algorithm either decides the instance or produces an equivalent \edgesfvs{} instance with $\bigO(k^{3})$ terminal edges and budget at most $k$.
\end{proposition}

\begin{proof}
\step{Pending pairs.}
Let $k_{0}$ and $k$ be the initial and remaining budgets.
Compute a solution to the input D-SFVS instance using the deterministic 8-approximation of \cite{ENZ}.
Convert the input to an \edgesfvs{} instance as in \Cref{formulation}.
Reject if the solution has size greater than $8k_{0}$.
Otherwise, denote the solution by $S$.
Maintain a set of unordered pending pairs of distinct original vertices, initially empty.
Each pending pair requires deleting at least one endpoint.
For any original vertices $x,y$ of the current instance (possibly outside $S$), call $(x,y)$ \emph{available} if $x=y$ or $\{x,y\}$ is not pending.

Forcing a vertex deletes it, removes it from $S$ and all pending pairs incident with it, and decreases $k$ by one.
Reject if $k<0$.
A vertex with more than $k$ pending partners is forced.
After this rule, more than $k^{2}$ pairs imply NO, since $k$ vertices cover at most $k^{2}$ pairs.
Retain all endpoints of pending pairs, including isolated ones.
To turn a terminal edge into a non-terminal edge, move it from $F$ to $E(G)$.
After each change, recompute the structures below.
The remaining set $S$ still hits every cycle containing a terminal edge, although it need not satisfy pending pairs.

\step{The auxiliary forest.}
To implement and analyze the rules, replace every terminal edge $uv$ by a path $u,a_{e},b_{e},v$ with two new private vertices, making only $a_{e}b_{e}$ a terminal edge.
Solutions are still restricted to deleting original vertices.
Remove $S$ and contract each connected component of $G-S$ (a \emph{bubble}).
By the forest criterion in \Cref{formulation}, the resulting multigraph of terminal edges is a forest.
Since $S$ contains only original vertices, deleting $S$ removes no terminal edge.
A bubble touches an original vertex outside the bubble if a non-terminal edge connects them.

Choose a maximal matching of the forest and orient its edges arbitrarily.
For a matched edge between bubbles $D,E$, record all pairs $(x,y)\in S^{2}$ with $x$ touching $D$ and $y$ touching $E$.
If none is available, make the edge non-terminal.
If a deletion set $Y$ satisfying all pending pairs is a solution after making this edge non-terminal but not before, there is a cycle disjoint from $Y$ whose only terminal edge before the change was this edge.
The first and last vertices of $S$ on the complementary path of non-terminal edges (which must meet $S$) yield an available pair.

\step{Charging paths.}
Choose one available pair per matched edge.
This gives an $x$--$y$ path containing a terminal edge, with all internal vertices in the two bubbles, or a cycle through $x$ if $x=y$.
For a fixed pair, these paths or cycles have disjoint interiors by the matching property.
Thus $k+1$ cycles force $x$, and $k+2$ paths with $x\ne y$ force the pair $\{x,y\}$.
Indeed, a deletion set $Y$ with $|Y|\le k$ and $x,y\notin Y$ is disjoint from at least two of these paths, whose union is a cycle containing a terminal edge.
Add the pair or force the vertex, and restart.

When neither rule applies, the matching has size $r\le(k+1)|S|^{2}$.
Every forest edge is incident with a matched bubble.
By acyclicity, at most $2r$ unmatched bubbles have degree at least two (each has at least two edges to matched bubbles).
It remains to count the unmatched leaves.

\step{Unmatched leaves.}
Let $\mathcal L$ be the set of unmatched leaves.
The bubble adjacent to a leaf $D\in\mathcal L$ (its opposite bubble) is matched and has degree at least two, since its matching edge differs from the leaf edge.
We call bubbles of degree at least two in the forest \emph{inner bubbles}.
An \emph{exit} of $D$ is any $z\in S$ touching it.
The private endpoint of the leaf edge in the opposite bubble has an original neighbor $q_{D}$ there; otherwise, it would be a singleton bubble of degree one.

\step{A blocker for a single exit.}
For each $z\in S$ touching an unmatched leaf, form the disjoint union of the subgraphs of $G$ induced by the original vertices of the inner bubbles.
Removing private vertices does not affect connectivity among original vertices, as private vertices have degree at most one in $G$.
Attach a distinct dummy leaf $d_{D}$ to $q_{D}$ for every $D\in\mathcal L$ touching $z$.
Several dummy leaves may have the same neighbor.
Apply Gallai's theorem to the dummy leaves.

If we find $k+1$ disjoint paths between dummy leaves, force $z$.
Each path lifts to a cycle through $z$ using its two leaf bubbles and their terminal edges.
The leaf bubbles are distinct across paths and disjoint from the inner bubbles, so the cycles share only $z$.
Otherwise, obtain a blocker $B_{z}$ of size at most $2k$, replacing dummy vertices in the blocker by their neighbors so that it contains only original inner vertices.
Set $B_{z}=\varnothing$ for $z\in S$ touching no unmatched leaf.

\begin{figure}[!
htbp]
\centering
\begin{tikzpicture}[papergraph]
\foreach \x/\i/\j in {0/1/4,2/2/5,4/3/6}{
\node[box,inner sep=3pt] (d\i) at (\x,1) {$D_{\i}$};
\node[v,label={below:$v_{\i}$}] (q\i) at (\x,-.4) {};
\draw[terminaledge] (d\i)--(q\i);
\ifnum\i=2\relax
\node[v,rectangle,label={below:$v_{\i}$}] (a\i) at (\x+7,-.4) {};
\else
\node[v,label={below:$v_{\i}$}] (a\i) at (\x+7,-.4) {};
\fi
\node[v,label={above:$v_{\j}$}] (p\i) at (\x+7,1) {};
\draw (p\i)--(a\i);}
\node[cut,label={above:$v_{7}$}](z)at(2,2.35){};
\draw (d1)--(z)--(d3) (z)--(d2);
\node[cut,label={above:$v_{8}$}] (other) at (4.35,2.35){};\draw (other)--(d3);
\draw(q1)--(q2)--(q3) (a1)--(a2)--(a3);
\draw[arr](4.9,.4)--node[above]{$v_{7}$}(6.2,.4);
\node at (2,-1.1){(a) Three leaf bubbles};
\node at (9,-1.1){(b) A blocker for $v_{7}$};
\end{tikzpicture}
\caption{For exit $v_{7}$, the dummy paths are hit by $B_{v_{7}}=\{v_{2}\}$.
Here $v_{i}=q_{D_{i}}$ and $v_{i+3}=d_{D_{i}}$ for $i\in[3]$.
The opposite private endpoint for $D_{2}$ becomes isolated in the auxiliary graph of non-terminal edges.
The exit $v_{8}$ is tested separately.
The figure omits the private subdivisions and the matching edge of the inner bubble.}\label{leaf}
\end{figure}
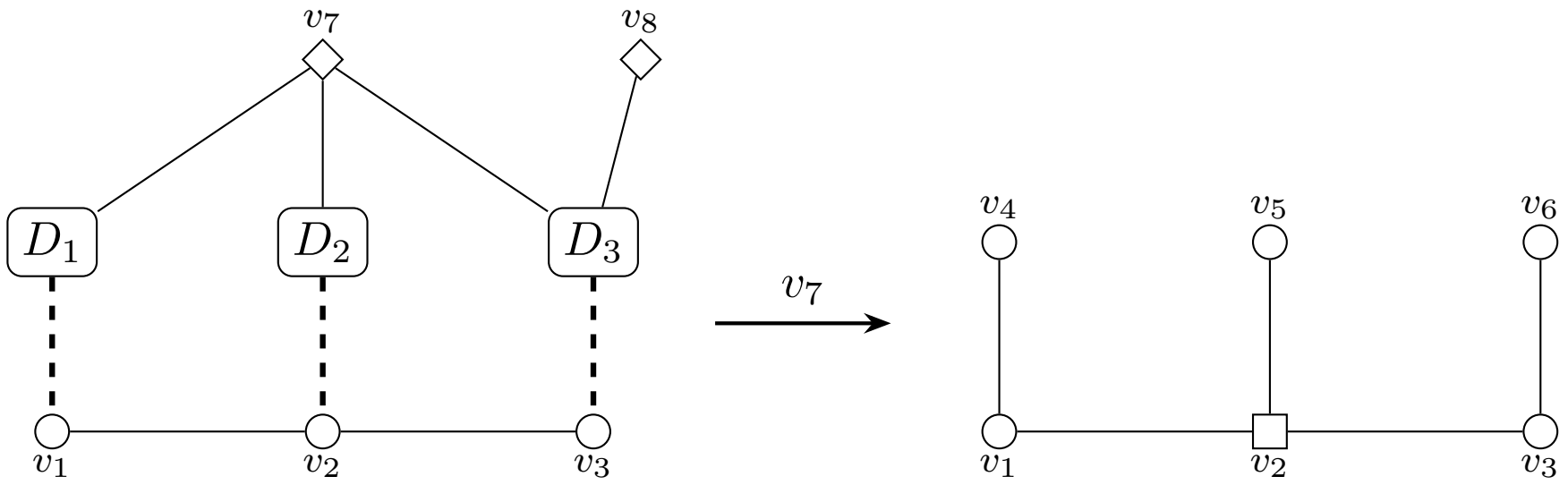

\Cref{leaf} illustrates the blocker construction.
The following counting argument uses a separate blocker for each possible exit.

\step{Counting with the individual blockers.}
For every $D\in\mathcal L$ and every exit $z$ of $D$, put $R_{z}=S\cup B_{z}$.
Let $C_{D,z}$ be the component of the auxiliary graph of non-terminal edges after deletion of $R_{z}$ that contains the opposite private endpoint.
This may be a singleton if $q_{D}$ was removed.
Record all pairs $(z,x)$ with $x\in R_{z}$ touching $C_{D,z}$.
If none of the pairs recorded for $D$ over all its exits is available, make its terminal edge non-terminal.

Indeed, if a deletion set $Y$ satisfying all pending pairs is a solution after making this edge non-terminal but not before, there is a cycle disjoint from $Y$ whose only terminal edge before the change was this edge.
The first vertex $z$ of $S$ along the complementary path of non-terminal edges starting from the leaf is an exit of $D$.
In the reverse traversal, the first vertex $x\in R_{z}$ is encountered at or before $z$.
Both $z$ and $x$ lie outside $Y$, so $(z,x)$ is available.

For a fixed $z$, the components $C_{D,z}$ are distinct for different leaves touching $z$.
If $q_{D}\in B_{z}$, the corresponding private endpoint is isolated.
Otherwise, a common component for distinct leaves $D,D'$ would connect $q_{D}$ and $q_{D'}$ outside $B_{z}$, yielding a dummy path avoiding $B_{z}$ even if $q_{D}=q_{D'}$.
Choose one available pair per leaf.
For a fixed pair $(z,x)$, the paths through the terminal edges of the leaves have disjoint interiors in distinct leaves and opposite components.
If $x=q_{D}\in B_{z}$, the last non-terminal edge goes from the private endpoint to $x$.
Apply the same forcing thresholds ($k+1$ cycles or $k+2$ paths), counting leaf charges separately from matched-edge charges.
When no rule applies,
\[
 |\mathcal L|\le (k+1)\sum_{z\in S}|R_{z}|\le(k+1)|S|(|S|+2k)=\bigO(k_{0}^{3}).
\]
The forest has at most $4r+|\mathcal L|$ nonisolated vertices and at most as many edges.
Since $|S|\le8k_{0}$ and $k\le k_{0}$, we have $|F|=\bigO(k_{0}^{3})$.
Represent each pending pair $\{x,y\}$ by two parallel terminal edges; after deleting any set $Y$, these edges form a forbidden cycle exactly when $x,y\notin Y$.
This adds at most $2k^{2}$ terminal edges.
The algorithm runs in polynomial time: each vertex is forced, each terminal edge made non-terminal, and each unordered pair added at most once.
\end{proof}

\begin{proof}[Proof of \Cref{main}]
Let $k_{0}$ be the input budget.
For D-VMWC, the two-fold expansion rule and \Cref{region} yield the claimed bounds.
For D-SFVS, apply \Cref{marks} to obtain an equivalent \edgesfvs{} instance with budget $k_{r}\le k_{0}$.
We have $|T|\le2|F|=\bigO(k_{0}^{3})$.
For $|T|,k_{r}\ge1$, \Cref{top} gives
\[
 \bigO(|T|^{3}k_{r}^{16})=\bigO(k_{0}^{25})\quad\text{vertices},\qquad
 \bigO(|T|^{4}k_{r}^{16})=\bigO(k_{0}^{28})\quad\text{non-terminal edges}.
\]
To return to the original D-SFVS formulation, apply the conversion in \Cref{formulation}.
The conversion adds $\bigO(k_{0}^{3})$ vertices and edges.

For U-SFVS, first apply \Cref{equiv} to obtain a D-SFVS instance and then run the same algorithm, declaring the final terminal vertices undeletable.
The endpoint-replacement argument in \Cref{formulation} also applies when the new terminal vertices are undeletable.
Since the initial clique construction is performed before kernelization, the same size bounds hold.

None of the reductions increases the budget.
If an instance is decided directly, we return a fixed YES- or NO-instance with budget zero.
Thus $0\le k'\le k_{0}$.
\end{proof}

\step{An improved randomized kernel.}
For D-SFVS, apply \Cref{marks} to obtain an equivalent \edgesfvs{} instance with budget $k_{r}$, and assume that terminal edges and a positive budget remain.
Replace every terminal edge by a path of length three with two private internal vertices, making only its middle edge a terminal edge.
This produces a simple instance with the same number of terminal edges.
If a solution deletes a private vertex, we can instead delete an original endpoint of the corresponding edge at no extra cost.

Write $G$ for the graph of non-terminal edges, $F$ for the terminal edges and $T$ for their endpoints.
The randomized representative-set construction of Hols and Kratsch~\cite[Section 3]{HK} gives a set $W\supseteq T$ of size $\bigO(|T|+|F|^{2} k_{r})$ that contains a minimum solution with high probability on a YES-instance.
Form the torso of $G$ on $W$, joining distinct vertices whenever a path in $G$ between them has all its internal vertices outside $W$.
Add back all terminal edges, including those parallel to torso edges.
For any deletion set $S\subseteq W$, the connectivity partition of the terminal vertices $T\del S$ in the torso after deleting $S$ is the same as in $G-S$.
By the forest criterion, every solution to the reduced instance is a solution to the original instance.
When $W$ contains a minimum solution, the reverse implication follows.
The final subdivision adds $\bigO(k_{0}^{3})$ vertices, yielding a randomized kernel for D-SFVS with $\bigO(k_{0}^{7})$ vertices.
This randomized consequence is independent of the deterministic theorem.

\section{Concluding Remarks}

We have obtained the first deterministic polynomial kernels on general graphs for both versions of Subset Feedback Vertex Set and for Vertex Multiway Cut with deletable terminal vertices, parameterized solely by the deletion budget $k$.

Our focus has been on establishing the existence of these kernels rather than optimizing their sizes.
Several steps offer promising avenues for improvement.
For example, reducing the $\bigO(b^{13/2})$ factor incurred when selecting a large connected piece in \Cref{split}, or refining the subsequent descent to a region with a smaller boundary, could lead to smaller kernels for all three problems.
For SFVS, it would be particularly useful to reduce the number of terminal edges in \Cref{marks} from $\bigO(k^{3})$ to $\bigO(k^{2})$ without increasing the budget.
With the current framework, such a reduction would yield deterministic kernels with $\bigO(k^{22})$ vertices and $\bigO(k^{24})$ edges for both versions, and a randomized kernel with $\bigO(k^{5})$ vertices for D-SFVS.

Our approach does not directly apply to U-VMWC: the expansion property required in \Cref{split} fails even on a three-vertex path with undeletable endpoints.
Despite the recent deterministic quasi-polynomial kernel of Eiben et al.~\cite{ESW}, whether U-VMWC admits a polynomial kernel parameterized solely by $k$ remains an important open problem.

\section*{AI Use Statement}

The main conclusions of this work were discovered by GPT-6.3 Astra. We simplified the argument and rewrote it based on our own understanding. When we prompted ChatGPT Astra further, it gave arguments suggesting that D-SFVS and D-VMWC can be improved to $\bigO(k^{7})$ and $\bigO(k^{6})$, respectively. These arguments are highly technical, and we have not been able to verify them. We also used this model to polish the text and create schematic figures. The authors take full responsibility for the content and correctness of the paper.

\clearpage
\appendix
\section{Proofs of the Preliminary Tools}\label[appendix]{appendix}

We prove the versions of \cite[Lemmas 4.1 and 7.1]{ESW} used in this paper.
The algebraic ingredient is \cite[Corollary 1.4]{KK}.

\begin{proof}[Proof of \Cref{degree-reduction}]
Let $G$ be a graph, let $P\subseteq V(G)$, and let $v$ have degree greater than $2|P|$.
Let $A=N_{G}(v)\del P$ and let $C$ be a minimum $(A,P\del\{v\})$-separator in $G-v$.
Replace $N_{G}(v)$ by $(N_{G}(v)\cap P)\cup C$.
Since $|C|\le |P|$, this decreases the number of edges and leaves $v$ with degree at most $2|P|$.
Put $R=\reach_{G-v-C}(A\del C)$.
Then $R\cap P=\varnothing$ and $N_{G}(R)\subseteq C\cup\{v\}$.

Fix $P_{0}\subseteq P$ and a partition of $P\del P_{0}$.
Let $S\subseteq V(G)\del P_{0}$ be a set whose deletion in the original graph $G-P_{0}$ separates different parts.
If $v\in P_{0}\cup S$, there is nothing to prove.
Otherwise, let $V$ be the vertex set of the component of $G-(P_{0}\cup S)$ containing $v$, and put $D=C\del(V\cup P_{0}\cup S)$.
The set $(C\del D)\cup(S\cap R)$ separates $A$ from $P\del\{v\}$ in $G-v$: a path avoiding it must first meet $C$ in $D$, and its prefix (possibly of length zero) gives a path from $v$ to that vertex in $G-(P_{0}\cup S)$, contradicting the definition of $D$.
All internal vertices of the prefix lie in $R$ and avoid $S$.
By the minimality of $C$, we have $|D|\le |S\cap R|$.
In the modified graph, use $S'=(S\del R)\cup D$.
Every vertex of $C\del(P_{0}\cup S')$ belongs to $V$, so $V\cup R$ has no neighbors outside it after deleting $P_{0}\cup S'$ in the modified graph, and $(V\cup R)\cap P=V\cap P$.
No vertices or edges outside this union are restored.
Thus $S'$ also separates different parts and $|S'|\le|S|$.

Conversely, let $S\subseteq V(G)\del P_{0}$ separate different parts in the modified graph after deleting $P_{0}$.
If $v\in P_{0}\cup S$, the two graphs agree after these deletions.
Otherwise, $v\notin P_{0}\cup S$.
Every vertex of $C\del(P_{0}\cup S)$ is adjacent to $v$.
Any neighbor of $v$ in the original graph that lies in a component of the modified graph after deleting $P_{0}\cup S$ not containing $v$ belongs to $A\del C$, and that component cannot contain a vertex of $P$ (a connecting path would avoid $v$ and $C$ in the original graph).
Restoring the original edges thus merges only components containing no vertex of $P$ into the component containing $v$.
The different parts therefore remain separated.
Repeating the rule yields the degree bound.
Each application strictly decreases the number of edges, so the process takes polynomial time and gives the required strict decrease whenever the initial maximum degree exceeds $2|P|$.
\end{proof}

\begin{proof}[Proof of \Cref{representative-families}]
Consider $N\ge1$ candidate tuples, each containing one element from each of $j\in\{1,2\}$ copies of a rank-$b$ gammoid and one from a uniform matroid of rank $u$.
The cases of an empty list or a layer of rank zero are immediate.
Realize the uniform matroid using $u$ private sources, each with an outgoing arc to every element.
Apply \cite[Corollary 1.4]{KK} with error $\delta=1/(100N)$ to the disjoint union of the layers (using their ground elements).
This gives simultaneous rank approximations for all layers over a common field and with a common scale $\tau$.
For $d=j+1$, associate each tuple with the tensor product of its $d$ element spaces.
Retain a tuple if it increases the dimension of the span of previously retained products by at least $0.8\tau^{d}$.
By the dimension bound, at most $(b+\delta)^{j}(u+\delta)/0.8<2b^{j}u$ tuples are retained.

Fix an independent witness that admits an extension from the list.
Project each factor onto the quotient by the span of the corresponding witness elements, and consider the first tuple in the greedy order that extends the witness.
Its projected product has dimension at least $(1-2\delta)^{d}\tau^{d}$.
Each earlier tuple fails to increase the rank in at least one layer, so its projected element space in that layer has dimension at most $2\delta\tau$.
Each of its other projected factors has dimension at most $(1+\delta)\tau$.
Taking a quotient cannot increase the dimension gained by adjoining a subspace, so the increase in dimension before taking the quotient, divided by $\tau^{d}$, is at least
\[
 (1-2\delta)^{d}-2(N-1)\delta(1+\delta)^{d-1}
 \ge 0.98^{3}-0.02(1.01)^{2}>0.8.
\]
Thus, the first tuple extending each witness is retained.
The fixed tensor degree and polynomial dependence on $1/\delta$ ensure a polynomial running time.
\end{proof}

\end{document}